\documentclass[a4paper,reqno,11pt]{amsart}

\usepackage[a4paper, scale={0.7,0.74}, marginratio={1:1}, footskip=7mm, headsep=10mm]{geometry}

\usepackage{cite}
\usepackage{amsmath,amsfonts,amssymb,amsthm,amscd,mathrsfs,mathdots,bbm,color,bm}
\numberwithin{equation}{section}
\usepackage{enumerate}
\usepackage{comment}
\usepackage[normalem]{ulem}

\usepackage{graphicx}
\usepackage{xcolor}
    \definecolor{Rosso}{cmyk}{0.3,1,1,0.2}	
    \definecolor{Blu}{cmyk}{1,0.6,0,0.2}	

\usepackage{hyperref}
    \hypersetup{colorlinks, linkcolor=Rosso, citecolor=Blu}

\usepackage{newtxmath}
\usepackage{newtxtext}
\usepackage{subcaption}

\usepackage{stmaryrd}

\DeclareFontFamily{U}{mathx}{}
\DeclareFontShape{U}{mathx}{m}{n}{<-> mathx10}{}
\DeclareSymbolFont{mathx}{U}{mathx}{m}{n}
\DeclareMathAccent{\widecheck}{0}{mathx}{"71}

\def\R{{\mathbb R}}
\def\C{{\mathbb C}}
\def\N{{\mathbb N}}

\def\Tr{\mathrm{Tr}}

\def\sinc{\operatorname{sinc}}

\newtheorem{thm}{Theorem}

\newtheorem{cor}{Corollary}
\newtheorem{prop}{Proposition}
\newtheorem{lem}{Lemma}

\theoremstyle{definition}
\newtheorem*{notation}{Notation}
\theoremstyle{remark}
\newtheorem{rem}{Remark}

\usepackage{mathtools}   % \coloneq, \xhookrightarrow
\usepackage{cases}       % numcases

\DeclareMathOperator{\SSpan}{Span}
\DeclareMathOperator{\Her}{H}
\DeclareMathOperator{\Lag}{L}
\DeclareMathOperator{\Erf}{Erf}
\newcommand*{\iu}{\mathrm{i}\mkern1mu} % imaginary unit
\newcommand*{\e}{\mathrm{e}}
\newcommand*{\dd}{\mathrm{d}}
\newcommand*{\xh}{\hat{x}}

\let\Gamma\varGamma
\let\varGamma\tempGamma
\renewcommand*{\SS}{\mathcal{S}}
\renewcommand*{\H}{\mathcal{H}}
\newcommand*{\HS}{\mathcal{H}_{\mathcal{S}}}
\newcommand*{\mat}[1]{\begin{pmatrix} #1 \end{pmatrix}}
\newcommand*{\cc}[1]{\overline{\displaystyle #1}}
\DeclarePairedDelimiter\norm{\lVert}{\rVert}
\newcommand*{\Ncount}{\mathcal{N}} % counting function (N = number of atoms)

\DeclareMathOperator{\Ran}{Ran}
\newcommand*{\Prob}{\mathbb{P}}

\begin{document}

\title[Sinc Euclidean random matrices and superradiant multiplets in dense atomic clouds]{Sinc Euclidean random matrices and \\ superradiant multiplets in dense atomic clouds}

\author{Giuliano Angelone}
\address{Dipartimento di Fisica, Universit\`a degli Studi di Bari, 70126 Bari, Italy \\
INFN, Sezione di Bari, 70126 Bari, Italy}
\email{giulianoangelone@gmail.com}

\author{Fabio Deelan Cunden}
\address{Dipartimento di Matematica, Universit\`a degli Studi di Bari, 70125 Bari, Italy\\ 
INFN, Sezione di Bari, 70126 Bari, Italy }
\email{fabio.cunden@uniba.it}

\author{Paolo Facchi}
\address{Dipartimento di Fisica, Universit\`a degli Studi di Bari, 70126 Bari, Italy \\
INFN, Sezione di Bari, 70126 Bari, Italy}
\email{paolo.facchi@ba.infn.it}

\author{Viviana Viggiano}
\address{Dipartimento di Fisica, Universit\`a degli Studi di Bari, 70126 Bari, Italy \\
INFN, Sezione di Bari, 70126 Bari, Italy}
\email{vivianaviggiano1@gmail.com}


\begin{abstract}
We consider a model of $N$ two-level atoms whose positions $X_i$ are independent and identically distributed in dimension three. The corresponding decay rate matrix is a Euclidean random matrix with sinc kernel, $S_N=\bigl(\sinc(\sqrt{M}|X_i-X_j|)\bigr)_{1\leq i,j\leq N}$, where $\sqrt{M}$ is the typical linear size of the atomic cloud in units of the inverse resonant wavenumber.
As $N\to\infty$  with $M$ fixed  (dense regime) the rescaled matrix $S_N/N$ converges almost surely, in Hilbert--Schmidt norm and after an embedding into a reproducing kernel Hilbert space, to a mean-field integral operator $\mathcal{S}$, so that the superradiant part of the spectrum of $S_N$ is asymptotically described by the spectrum of $\mathcal{S}$.
For an absolutely continuous rotationally invariant distribution, the nonzero spectrum of $\mathcal{S}$ is organized into angular-momentum multiplets, and the null space is infinite dimensional. For a Gaussian cloud, we obtain explicit eigenvalues and their asymptotic behaviour. At finite $N$, random sampling lifts the multiplet degeneracies, with splittings of order $N^{-1/2}$ in the spectrum of $S_N/N$. 
Each eigenvector belonging to a fixed multiplet asymptotically
samples a mean-field eigenfunction within that multiplet;
 for the triplet, this mixing is a random rotation of
the cloud, which can be reconstructed from the dipole moments of the
eigenvectors.

\end{abstract}

\maketitle

\section{Introduction}
\subsection{Decay rate matrix}
\label{sec:decay_rate_matrix}
Cooperative effects in atom-photon systems, widely investigated after the work of Dicke~\cite{Di54}, lead to interesting collective phenomena for a large number of atoms such as superradiance~\cite{AKKG16}, subradiance~\cite{GAK16} and the collective Lamb shift~\cite{scully_lamb}; we refer to the reviews~\cite{GrHa82, GRK17} and references therein. 
Consider a \emph{cloud} of $N$ identical atoms at fixed positions $x_1,\dots,x_N\in\R^3$, each modelled as a two-level system with transition frequency $ck_{\mathrm a}$. In the weak-excitation regime, the dynamics is restricted to the single-excitation $N$-dimensional subspace $\SSpan\{e_n\}_{n=1}^N$, where $e_n$ is the state vector in which only the $n$-th atom is excited, and we write the state of the atoms as 
\[
v(t)=\sum_{n=1}^N v_n(t)\, e_n .
\]
In the Markov approximation, and neglecting the vectorial nature of light (scalar coupled-dipole model~\cite{Le70, ScSv09b, BPBPK11}), the amplitudes $(v_1(t),\ldots,v_N(t))$ satisfy a linear differential equation with constant coefficients:
\[
\iu\frac{\dd}{\dd t}v(t)=H_{\mathrm{eff}}v(t),
\qquad
H_{\mathrm{eff}}=H_N-\frac{\iu \Gamma}{2}S_N,
\]
where $H_N$ and $S_N$ are real symmetric matrices and $\Gamma>0$ is the single-atom decay rate (natural linewidth of the transition). Their entries are
\[
(H_N)_{ij}
=-\frac{\Gamma}{2}\frac{\cos(k_{\mathrm a} r_{ij})}{k_{\mathrm a} r_{ij}}(1-\updelta_{ij}),
\qquad
(S_N)_{ij}=\frac{\sin(k_{\mathrm a} r_{ij})}{k_{\mathrm a} r_{ij}},
\]
with $r_{ij}=|x_i-x_j|$ being the Euclidean distance.  The effective Hamiltonian $H_{\mathrm{eff}}$ is generally a non-normal matrix, whose damping term $S_N\geq0$ is the so-called \emph{decay rate matrix}. Indeed, if we diagonalise 
\begin{equation*}
    S_N=\sum_{n=0}^{N-1}\lambda_n(S_N) \,\mathcal{P}_n,\qquad \lambda_n(S_N)\geq0,
\end{equation*}
the identity
\begin{equation*}
    \frac{\dd}{\dd t}\|v(t)\|^2=-\Gamma \langle v(t)| S_N v(t)\rangle,
\end{equation*}
gives
\begin{equation*}
    \frac{\dd}{\dd t}\|v(t)\|^2=-\Gamma\sum_{n=0}^{N-1}\lambda_n(S_N) \|\mathcal{P}_nv(t)\|^2.
\end{equation*}
Hence, $\Gamma\lambda_n(S_N)$ are the collective decay rates: the components with $\lambda_n(S_N)\gg1$ decay rapidly by photon emission (\emph{superradiant modes}), while the long-time dynamics takes place in the subspaces with $\lambda_n(S_N)\ll1$ (\emph{subradiant modes}). Since in general $[H_N,S_N]\neq0$, the coherent part $H_N$ mixes these subspaces, and this picture is exact only at short times; nevertheless, the spectrum of $S_N$ is a natural object to quantify super- and subradiance~\cite{GRK17, BGAK14, Vig23}.

In recent years cooperative effects have attracted a lot of interest both from the theoretical side, aiming at a comprehensive understanding of the physical processes involved, and from the experimental point of view, with  intensive research on light-matter interfaces. Typical applications range from quantum optics and photonics to quantum information and communication, see~\cite{DLCZ, HSP10} and references therein.
In this paper we study the cooperative decay for a three-dimensional atomic cloud with spherically symmetric (in particular Gaussian) distribution~\cite{BPC11}.  This amounts to considering the spectral properties of the decay rate matrix $S_N$  when the positions $x_1,\ldots,x_N$ of the atoms are random~\cite{BGAK14, CKB18, Vig23, Vig25}. The resulting matrix $S_N$ is thus a Euclidean random matrix~\cite{Casaburi26, parisi, Parisi06, bordenave, GoSk11, Jiang15}. We consider a high-density regime in which the random matrix $S_N$ is asymptotically described by a mean-field integral operator. 

\subsection*{Notation}\label{sec:notation}
 We use spherical coordinates, writing $x=r\xh$ where $r=|x|$ is the radius while $\xh=x/r$ is a vector on the unit sphere $\mathbb{S}^2$ in $\R^3$, with surface measure $\dd\xh$ (so that $\int_{\mathbb{S}^2}\dd\xh=4\pi$).

\subsection{Setting}\label{sec:setting}
Let $M>0$ and let $(X_i)_{i\ge 1}$ be independent and identically distributed (i.i.d.) $\R^3$-valued random variables with law $\rho$,
representing the positions of the atoms in the cloud. For $N\geq1$, define the Euclidean random matrix 
\begin{equation}\label{eq:SN}
S_N=\Bigl(\sinc\bigl(\sqrt{M}|X_i-X_j|\bigr)\Bigr)_{1\le i,j\le N},
\end{equation}
where $\sinc(r)=\sin (r)/r$ for $r\neq0$ and $\sinc(0)=1$. We often suppress the dependence on $M$, for brevity. The matrix~\eqref{eq:SN} is the random decay rate matrix (see Sec.~\ref{sec:decay_rate_matrix}) of an atomic cloud where $N$ is the number of atoms, and $M$ is the squared size of the cloud in units of the reduced resonant wavelength $1/k_{\mathrm a}$.
The matrix $S_N$ is real symmetric and nonnegative definite, with $(S_N)_{ii}=1$ and $\operatorname{Tr} S_N=N$. Its spectrum (for each realisation of the $X_i$'s) depends strongly on $M$, reflecting the nonlinearity of the $\sinc$ function. The parameter $M$ sets the scale of the cloud: the points $\sqrt{M}X_i$ occupy a volume of order $M^{3/2}$, so that the typical density is
\begin{equation*}
\frac{N}{M^{3/2}}.
\end{equation*}
In~\cite{Vig23,Vig25} a  detailed (mostly numerical) study of the spectral properties of $S_N$ was performed in the regime $N,M\to\infty$ with `cooperativeness parameter' $b_0\coloneq N/M>0$ fixed.  One of the main conclusions of~\cite{Vig23} is that, for fixed $b_0$, the microscopic spectral properties of $S_N$ in the bulk of the spectrum are described by the Gaussian orthogonal ensemble universality class of random matrix theory.

In this paper we wish to study the spectral properties of $S_N$ for $N\to\infty$, with $M$ fixed; this limit corresponds to a high-density regime, with density of order $N$. Consider the rescaled matrix
\begin{equation}\label{eq:rescaled_S}
    \widetilde{S}_N=\frac{1}{N}S_N.
\end{equation} 
Notice that under this rescaling, for large $N$, the superradiant rates that scale with the system size, namely the eigenvalues of $S_N$ of order $N$, correspond to positive eigenvalues of $\widetilde{S}_N$, while the rest of the spectrum of $S_N$ collapses to zero. As $N\to\infty$, one expects (see the discussion in~\cite[Sec.~III.C.]{Vig23}) the random matrix $\widetilde{S}_N$ to converge, in a suitable sense, to the linear operator $\mathcal S$ on  $L^2(\R^3,\dd\rho)$ defined by
\begin{equation}\label{eq:S-def}
(\mathcal S \Psi)(x)
= \int_{\R^3} \sinc\bigl(\sqrt{M}|x-y|\bigr)\Psi(y)\,\dd\rho(y).
\end{equation}
The integral operator $\mathcal S$ provides a mean-field (continuous-density) description of the system, in which the sum over the atoms is replaced by an integral over their density~\cite{BPC11, Pio23}. As argued in~\cite{BCKP12}, the operator $\SS$ shares some formal properties with Mie's theory of scattering, thus suggesting that the atomic cloud in this regime interacts with the light as a `classical medium' with a complex refractive index, whose imaginary part is related to  atomic decay.

\subsection{Overview of the results and take-home messages}\label{sec:takehome}
Our main findings can be summarised as follows.
\begin{enumerate}[(i)]
\item \emph{Mean-field limit of the Euclidean random matrix.} For fixed $M$ and $N\to\infty$, the rescaled decay rate matrix $S_N/N$ converges almost surely to the integral operator $\SS$ in Hilbert--Schmidt norm, once both are realised on the reproducing kernel Hilbert space of the sinc kernel (Theorem~\ref{thm:norm}). Hence, the superradiant decay rates are $\Gamma\lambda_n(S_N)=\Gamma N\lambda_n(\SS)+o(N)$, and the corresponding eigenvectors are, uniformly, discrete samplings of eigenfunctions of $\SS$ (Corollaries~\ref{cor:convergence} and~\ref{cor:eigenfun}). These statements hold for any law $\rho$ of the atomic positions.
\item \emph{Exactly solvable mean-field spectrum.}
For a cloud with an absolutely continuous spherically symmetric
law $\rho$, the eigenfunctions of $\SS$  associated with nonzero eigenvalues
can be chosen as products of spherical Bessel functions and
spherical harmonics, and each eigenvalue $\lambda_\ell$ has
multiplicity at least $2\ell+1$ (Theorem~\ref{thm:spherical}).
For a Gaussian cloud the eigenvalues are obtained in closed form as well (Theorem~\ref{thm:main}), they are strictly decreasing in $\ell$ and $(2\ell+1)$-fold degenerate. 
The superradiant modes are thus organised in multiplets labelled by
angular momentum. They interpolate between the Dicke limit $M\to0$,
with a single isotropic superradiant mode, and the large-cloud limit
$M\to\infty$, in which a number of modes of order $M$ carries an
appreciable fraction of the total spectral weight, with decay rates
of order $\Gamma N/M$ and a nontrivial spectral profile on the scale
$\ell\sim\sqrt M$.
\item \emph{Few superradiant modes, many zero modes.} For a Gaussian cloud, the mean-field eigenvalues decay super-exponentially in $\ell$, and $\SS$ has an infinite-dimensional kernel: 
for every $\epsilon>0$, the number of decay rates
$\Gamma\lambda_n(S_N)$ exceeding $\epsilon\Gamma N$
remains bounded as $N\to\infty$. Moreover,
$\lambda_{n_N}(S_N)=o(N)$ almost surely whenever
$n_N\to\infty$ with $n_N<N$; these modes are not
resolved on the mean-field scale.
\item \emph{Finite-size effects.} At finite $N$ the rotational symmetry is broken by the random positions of the atoms: each multiplet splits on the scale $1/\sqrt{N}$, the relative accuracy of the mean-field prediction deteriorates for large $\ell$,
and the eigenvectors asymptotically sample orthogonal linear combinations of mean-field eigenfunctions within each multiplet. For the triplet, this mixing can be interpreted as a random rotation  of the cloud and reconstructed from the eigenvectors' dipole moments (Proposition~\ref{prop:UR}). The mean maximal radius $\sqrt{2\log (N)}\left[1+o(1)\right]$ of the cloud limits the number of observable lobes of the eigenfunctions.

\end{enumerate}

\subsection{Outline}
In Sec.~\ref{sec:results} we present our main results: the random matrix is described by a mean-field theory involving an integral operator (Sec.~\ref{sec:convergence}), for which we give an explicit spectral decomposition for a spherically symmetric cloud (Sec.~\ref{sec:spherical}), together with its consequences for the eigenvectors (Sec.~\ref{sec:multiplets}) and its specialisation to a Gaussian cloud (Sec.~\ref{sec:gaussian}). In Sec.~\ref{sec:comparison} we present a detailed comparison of  the mean-field spectral properties with those of $S_N$, obtained by numerical diagonalisation. Sec.~\ref{sec:proofs} contains the mathematical background and the proofs of our results. In Appendix~\ref{app:radius} we estimate the radius of a Gaussian cloud of $N$ atoms.

\section{Results}
\label{sec:results}
\subsection{Convergence to the mean-field operator}\label{sec:convergence}
The first difficulty in relating $\mathcal{S}$ and $\widetilde{S}_N$ is that they act on different spaces: $\mathcal{S}$ is an integral operator on the functional space $L^2(\R^3,\dd\rho)$, while $\widetilde{S}_N$ is a finite dimensional (random) matrix. To compare the two objects we need a common space on which both act. The construction below, borrowed from statistical learning theory~\cite{CuSm02, SmZh07, CuZh07, RoBeDeVi10}, embeds the finite-dimensional matrix problem into the same functional space where the non-trivial part of $\SS$ acts, allowing us to compare the eigenvalues and eigenvectors of $\widetilde{S}_N$  with those of $\SS$.
\par

\subsection*{Notation}\label{sec:notation2}
We write $\N=\{0,1,2,\dots\}$.
 Inner products $\langle\cdot|\cdot\rangle$ are antilinear in the first argument. For a bounded operator $A$ on a Hilbert space $\H$ we denote by $\|A\|=\|A\|_{B(\H)}$ its operator norm, by $\|A\|_2=(\Tr A^*A)^{1/2}$ its Hilbert--Schmidt norm, and by $\|A\|_1=\Tr|A|$ its trace norm; $\mathfrak{S}_2(\H)$ and $\mathfrak{S}_1(\H)$ are the corresponding classes of Hilbert--Schmidt and trace-class operators. The eigenvalues of a nonnegative compact operator $A$ are denoted by $\lambda_0(A)\ge\lambda_1(A)\ge\cdots\ge 0$, each repeated according to its multiplicity. If $A$ has finite rank $r$ we set $\lambda_n(A)=0$ for $n\ge r$, so that $(\lambda_n(A))_{n\ge0}$ is an infinite sequence for every $A$ and the spectra of operators of different ranks can be compared term by term; this is what we shall do with the finite-rank empirical operators and the mean-field one. We write $\bm{1}_B$ for the indicator function of a set $B$.

Consider the  Hilbert space $\mathcal{H}_{\mathcal{S}}\coloneq\Ran(\mathcal{S}^{1/2})$, a subspace of $L^2(\R^3,\dd\rho)$ with norm
\begin{equation}
\|f\|_{\mathcal{H}_{\mathcal{S}}}\coloneq\|\mathcal{S}^{-1/2} f\|_{L^2(\R^3,\dd\rho)}.
\end{equation}
This space can be
identified with the \emph{reproducing kernel Hilbert space}
\cite{Aronszajn50, StSc12} of the kernel
$\sinc(\sqrt M|x-y|)$ restricted to $E_\rho\times E_\rho$, with $E_\rho=\operatorname{supp}\rho$ being the support of $\rho$.
Its elements have unique bounded continuous representatives
on $E_\rho$; see Sec.~\ref{sec:RKHS}.
In the following construction, point evaluations are
understood for $x\in E_\rho$.

On the probability-one event that $X_i\in E_\rho$ for every
$i\ge1$, define the sampling operator
\[
T_N\colon \mathcal{H}_{\mathcal{S}} \to \C^N,\qquad 
T_N f\coloneq \frac{1}{\sqrt{N}} \bigl(f(X_1),\ldots,f(X_N)\bigr),\qquad f\in \mathcal{H}_{\mathcal{S}},
\]
with its adjoint 
\[
T_N^* \colon \C^N \to \mathcal{H}_{\mathcal{S}},\quad (T_N^* v)(x) = \frac{1}{\sqrt{N}} \sum_{i=1}^N v_i \, \sinc\bigl(\sqrt{M}|x-X_i|\bigr),
\quad x\in E_\rho, \quad v=(v_i)_{1\le i\le N} \in \C^N.
\]
 Define the \emph{empirical operator}
\begin{equation}
\widehat{\mathcal S}_N \coloneq T_N^* T_N \colon  \mathcal{H}_{\mathcal{S}} \to  \mathcal{H}_{\mathcal{S}},
\end{equation}
whose action is
\begin{equation}
(\widehat{\mathcal S}_N f)(x)
=
\frac{1}{N} \sum_{i=1}^N\sinc\bigl(\sqrt{M}|x-X_i|\bigr)f(X_i) ,
\qquad 
f \in  \mathcal{H}_{\mathcal{S}}, \qquad x\in E_\rho.
\end{equation}

The crucial observation is that the operator $T_N T_N^* \colon \C^N \to \C^N$ coincides with the random matrix $\widetilde{S}_N$ in~\eqref{eq:rescaled_S}, and the two operators  $\widetilde S_N = T_N T_N^*$ and $\widehat{\mathcal S}_N = T_N^* T_N$ have the same nonzero eigenvalues, counted with multiplicity: 
\begin{equation}
  \lambda_n(\widetilde{S}_N)=\lambda_n(\widehat{\mathcal{S}}_N), \qquad n\in\N.  
\end{equation}
Moreover, if $v_n\in \C^N$ is a normalised eigenvector of $\widetilde{S}_N$ with eigenvalue $\widetilde{\lambda}_n>0$, then the \emph{empirical eigenfunction}
\begin{equation}\label{eq:empeig}
f_n\coloneq \frac{1}{\sqrt{\widetilde{\lambda}_n}}T_N^\ast v_n
\end{equation}
is a normalised eigenfunction of $\widehat{\mathcal S}_N$ with the same eigenvalue. Conversely, if $f$ is a normalised eigenfunction of $\widehat{\mathcal S}_N$ with eigenvalue $\lambda>0$, then $T_N f/\sqrt{\lambda}$ is a normalised eigenvector of $\widetilde S_N$ with the same eigenvalue.

The spectral properties of the rescaled matrix $\widetilde S_N$ can thus be studied through the operator $\widehat{\mathcal S}_N$, which in turn acts on the subspace $\mathcal{H}_{\mathcal{S}}$ of $L^2(\R^3,\dd\rho)$ where $\mathcal S$ is non-trivial. (The space  $\mathcal{H}_{\mathcal{S}}$ is dense in $(\ker\mathcal{S})^\perp$; moreover, the restriction of $\SS$ to $(\ker\mathcal{S})^\perp$ can be unitarily mapped in $\HS$, where it acts with the same integral expression. See Sec.~\ref{sec:RKHS} and Eqs.~\eqref{eq:AK}--\eqref{eq:Kkaction} below.) 
\par

We can now state our first main result. It holds for any law $\rho$, and it is a particular instance of Theorem~\ref{thm:as-normcongergence} in Sec.~\ref{sec:RKHS}, which in turn is a variant of existing results on kernel matrices~\cite{KoGi00,RoBeDeVi10}.

% % % % % % % % % % % % % % % % % % % % % % % % % % % % % % % % % % % % % % % % %
\begin{thm}[Hilbert--Schmidt convergence]\label{thm:norm}
As $N \to \infty$,
\[
\|\widehat{\mathcal S}_N - \mathcal{S}\|_{2} \to 0
\quad \text{almost surely,}
\]
where $\|\cdot\|_2$ is the Hilbert--Schmidt norm of operators on $\HS$. In particular, $\|\widehat{\mathcal S}_N - \mathcal{S}\| \to 0$ almost surely.
\end{thm}
% % % % % % % % % % % % % % % % % % % % % % % % % % % % % % % % % % % % % % % % %
Convergence in Hilbert--Schmidt norm controls the spectrum, by the Hoffman--Wielandt inequality and the continuity of spectral projections~\cite{Ka76, DaKa70, Bh97}.

% % % % % % % % % % % % % % % % % % % % % % % % % % % % % % % % % % % % % % % % %
\begin{cor}\label{cor:convergence}
Let $(\lambda_n(\mathcal{S}))_{n\ge0}$ and $(\lambda_n(\widehat{\mathcal{S}}_N))_{n\ge0}$ be the eigenvalues of $\mathcal{S}$ and of $\widehat{\mathcal{S}}_N$, in nonincreasing order. Note that $\widehat{\mathcal{S}}_N$ has rank at most $N$, so that $\lambda_n(\widehat{\mathcal{S}}_N)=0$ for $n\geq  N$. Then, almost surely:

\begin{enumerate}
\item 
\[
\sum_{n\ge0} |\lambda_n(\mathcal S) - {\lambda}_n(\widehat{\mathcal{S}}_N)|^2 \to 0, 
\]
\item Let $\lambda>0$ be an eigenvalue of $\mathcal S$ of multiplicity $d$. 
Choose $0<\epsilon<\lambda$ so that the closed interval
$[\lambda-\epsilon,\lambda+\epsilon]$ contains no
spectral point other than $\lambda$, and set
\[
P=\bm{1}_{(\lambda-\epsilon,\lambda+\epsilon)}(\mathcal S).
\]
Then for $N$ large, $\widehat{\mathcal S}_N$ has exactly $d$ eigenvalues in $(\lambda-\epsilon,\lambda+\epsilon)$, and if $P_N$ is the corresponding spectral projection,
\[
\|P_N-P\|\to0,
\]
where $\|\cdot\|$ is the operator norm in $\mathcal{H}_{\mathcal{S}}$.
\end{enumerate}
\end{cor}
% % % % % % % % % % % % % % % % % % % % % % % % % % % % % % % % % % % % % % % % %

In physical terms, Corollary~\ref{cor:convergence} says that, for large $N$, the positive eigenvalues of the decay rate matrix~\eqref{eq:SN} are 
$$
\lambda_n(S_N)=N\lambda_n(\widehat{\mathcal{S}}_N)=N\lambda_n(\SS)+o(N),
$$ 
uniformly in $n$: the superradiant rates, which scale with the number of atoms, are given by the eigenvalues of the mean-field operator $\SS$, and the corresponding eigenvectors of $S_N$ converge to (multiplets of) eigenfunctions of $\SS$. Since $\sum_n\lambda_n(\SS)=\Tr\SS=1<\infty$, for every $\epsilon>0$ only finitely many decay rates exceed $\epsilon\Gamma N$. Moreover,
$\lambda_{n_N}(S_N)=o(N)$ whenever
$n_N\to\infty$ with $n_N<N$:
the bulk of the spectrum of $S_N$, including the subradiant modes, is not resolved on the mean-field scale.

\subsection{Spectrum of the mean-field operator for a cloud with spherically symmetric law}
\label{sec:spherical}
From now on we take $\rho$ to be an absolutely continuous
spherically symmetric probability measure on $\R^3$
with full support, so that
\begin{equation}\label{eq:radialdecomp}
\dd\rho(x)=\dd\rho_{\textup{r}}(r)\,\frac{\dd\xh}{4\pi},
\end{equation}
where $\dd\xh$ is the surface measure on $\mathbb{S}^2$ and the radial measure $\rho_{\textup{r}}$, namely the law of the radius $|X_1|$, is a probability measure on $\R_+$. In this case the spectral decomposition of $\SS$ is explicit.

 \begin{notation} We denote by $j_{\ell}(r)$ the spherical Bessel function of order $\ell$~\cite[Eq.~(10.47.3)]{NIST}, and by $\{ Y_{\ell,m} \}$ the orthonormal basis of complex spherical harmonics of $L^2(\mathbb{S}^2)$~\cite[Eq.~(14.30.1)]{NIST}. For visualisation purposes it will be convenient to use the \emph{real} spherical harmonics
\begin{align}\label{eq:realSH}
Y_\ell^m(\xh)&\coloneq
\begin{cases}
\displaystyle
    \frac{(-1)^m}{\sqrt{2}}\bigl(Y_{\ell,m}(\xh)+\overline{Y_{\ell,m}(\xh)}\bigr), &m>0,\\[8pt]
    \displaystyle
    Y_{\ell,0}(\xh),&m=0,\\[8pt]
    \displaystyle
    \frac{(-1)^m}{\iu\sqrt{2}}\bigl(Y_{\ell,|m|}(\xh)-\overline{Y_{\ell,|m|}(\xh)}\bigr), &m<0,
\end{cases}    
\end{align}
 obtained from the complex spherical harmonics by a unitary change of basis~\cite{Chis76, BlFlBe97}.
\end{notation}

% % % % % % % % % % % % % % % % % % % % % % % % % % % % % % % % % % % % % % % % %
% % % % % % % % % % % % % % % % % % % % % % % % % % % % % % % % % % % % % % % % %
\begin{thm}[Spectral decomposition]\label{thm:spherical}
Let $\rho$ be an absolutely continuous spherically symmetric probability measure on $\R^3$. Then $\SS$ is Hilbert--Schmidt (hence compact) and self-adjoint in $L^2(\R^3,\dd\rho)$, with spectral decomposition
\begin{equation}\label{eq:specdec}
\mathcal S \Psi =
\sum_{\ell=0}^{\infty}
\sum_{m=-\ell}^{\ell}\lambda_{\ell}\langle \Psi_{\ell, m}|\Psi\rangle_{L^2(\R^3,\dd\rho)}
\Psi_{\ell, m},
\end{equation}
where
\begin{equation}\label{eq:lambdagen}
\lambda_\ell=\int_{0}^{\infty} j_{\ell}^2(\sqrt{M} r)\,\dd\rho_{\textup{r}}(r)=\mathbb{E}\bigl[j_\ell^2(\sqrt{M}\,|X_1|)\bigr]>0 ,
\end{equation}
and the normalised eigenfunctions can be chosen real and given by
\begin{equation}\label{eq:eigenfunctions}
\Psi_{\ell, m}(x)
\coloneq
\sqrt{\frac{4\pi}{\lambda_\ell}}
\, j_\ell(\sqrt{M}r)
\, Y_{\ell}^m(\xh),
\qquad \ell\in \N, \quad m=-\ell,\ldots,\ell.
\end{equation}
Moreover $\SS$ is trace class, with
\begin{equation}\label{eq:tr1}
\Tr\bigl(\SS\bigr) =\sum_{\ell=0}^{\infty}(2\ell+1)\lambda_\ell=1 ,
\end{equation}
so that $\lambda_\ell\to 0$ as $\ell\to\infty$, and the null space $\ker\SS$ is infinite dimensional (infinitely many zero modes).
\end{thm}
% % % % % % % % % % % % % % % % % % % % % % % % % % % % % % % % % % % % % % % % %

Equation~\eqref{eq:tr1} is the mean-field counterpart of 
$$
\Tr\,\widetilde{S}_N=1,
$$ 
which follows from $(S_N)_{ii}=1$; it also shows that only finitely many eigenvalues of $\SS$ exceed any given $\epsilon>0$, as anticipated after Corollary~\ref{cor:convergence}. 
The $(2\ell+1)$-dimensional angular-momentum sectors
are dictated by rotational symmetry, and the multiplet structure of the spectrum is reminiscent of the orbitals of a central-field atom. The rank-one structure~\eqref{eq:lambdagen} of the radial problem, which is the source of both the explicit eigenfunctions and the large null space, was already noticed in the physics literature~\cite{BPC11, BCKP12, PBC13, Pio23}; see Sec.~\ref{sec:previous}.

 Theorem~\ref{thm:spherical} labels the eigenvalues of $\SS$ by the angular momentum $\ell$, while in Corollary~\ref{cor:convergence} they are listed in nonincreasing order with their multiplicities, as in Sec.~\ref{sec:notation2}. The two labellings are related as soon as $\ell\mapsto\lambda_\ell$ is strictly decreasing, which we assume from now on.  
 Since $\sum_{k<\ell}(2k+1)=\ell^2$, we then have
\begin{equation}\label{eq:multiplet-index}
\lambda_{n(\ell,m)}(\SS)=\lambda_\ell,\qquad n(\ell,m)\coloneq\ell(\ell+1)+m,\qquad m=-\ell,\dots,\ell .
\end{equation}
As $m$ runs over the $2\ell+1$ values $-\ell,\dots,\ell$, the index $n(\ell,m)$ runs over the consecutive integers $\ell^2,\dots,(\ell+1)^2-1$. We shall say that the index $n$ \emph{belongs to the $\ell$-th multiplet}, and write
\begin{equation}\label{eq:ellofn}
\ell(n)\coloneq\lfloor\sqrt{n}\rfloor,
\end{equation}
when $n=n(\ell,m)$ for some $|m|\le\ell$. Since $\lambda_\ell$ is exactly $(2\ell+1)$-fold degenerate, which value of $m$ is attached to which index within a multiplet is here a matter of convention; 
at finite $N$ the degeneracy is lifted, and the label $m$ within each empirical multiplet is only an indexing convention. For the triplet, a correspondence with the real spherical harmonics can be established by aligning the cloud as described in Sec.~\ref{sec:triplet}.

\subsection{Multiplet structure of the eigenvectors}\label{sec:multiplets}
The eigenvectors of $\widetilde S_N$ converge to those of $\SS$ in a sharper sense than the one provided by Corollary~\ref{cor:convergence}. Denote by $P_N^{(\ell)}$ and $P^{(\ell)}$ the orthogonal projections associated respectively with the $\ell$-th multiplet subspaces of $\HS$ 
 \begin{equation*}
\SSpan\{f_{n(\ell,m)}\}_{| m|\le\ell}\quad\text{and}\quad \SSpan\{\Psi_{\ell,m}\}_{| m|\le\ell}
\end{equation*}
 where $n(\ell,m)$ is the multiplet labelling of Eq.~\eqref{eq:multiplet-index}. 
 Part~2 of Corollary~\ref{cor:convergence}, applied to $\lambda=\lambda_\ell$, gives
\begin{equation}\label{eq:Pellconv}
    \|P_N^{(\ell)} -P^{(\ell)}\|\to 0,\quad N\to \infty,\quad\text{almost surely},
\end{equation}
and implies the following result.

% % % % % % % % % % % % % % % % % % % % % % % % % % % % % % % % % % % % % % % % %
\begin{cor}\label{cor:eigenfun}
Let $U^{(\ell)}$ be the $(2\ell+1)\times (2\ell+1)$  matrix 
\begin{equation}
U^{(\ell)}_{mn}\coloneq\frac{\langle \Psi_{\ell,m}|f_n \rangle_{\HS}}{\|\Psi_{\ell,m}\|_{\HS}} =\sqrt{\lambda_\ell}\langle \Psi_{\ell,m}|f_n \rangle_{\HS}
\end{equation}
for $| m|\le \ell$ and $n$ in the $\ell$-th multiplet. Then, almost surely, as $N\to \infty$:
\begin{enumerate}
\item $U^{(\ell)}$ is asymptotically unitary, that is
\begin{equation}
    {U^{(\ell)}}^{\dagger} U^{(\ell)}\to I\quad \text{and}  \quad U^{(\ell)}{U^{(\ell)}}^\dagger\to I.
\end{equation}
\item We have the uniform convergence
\begin{equation}\label{eq:pwc1}
    \sup_{x\in\R^3}\biggl|f_n(x)-\sqrt{\lambda_\ell}\sum_{m=-\ell}^\ell U_{mn}^{(\ell)}
    \Psi_{\ell,m}(x)\biggr|\to 0
\end{equation}
for any $n$ in the $\ell$-th multiplet.
\item We have the component-wise convergence
\begin{equation}\label{eq:pwc3}
    \max_{1\le i\le N}\biggl| \sqrt{N} v_{n,i} - \sum_{m=-\ell}^\ell U_{mn}^{(\ell)}
    \Psi_{\ell,m}(X_i)\biggr|\to 0
\end{equation}
for any $n$ in the $\ell$-th multiplet. 
\end{enumerate}
\end{cor}
% % % % % % % % % % % % % % % % % % % % % % % % % % % % % % % % % % % % % % % % %

\begin{rem}
Notice that without loss of generality we can choose $v_n$ and $f_n$ to be real, so that the overlap matrix $U^{(\ell)}$ has real entries and for large $N$ is asymptotically \emph{orthogonal}. We adopt this choice in the following.
\end{rem}

\subsection{Gaussian cloud}\label{sec:gaussian}
We now specialise to the standard Gaussian measure on $\R^3$,
\begin{equation}\label{eq:Gauss}
\dd\rho(x)=(2\pi)^{-\frac{3}{2}} \e^{-\frac{|x|^2}{2}}\,\dd x ,
\end{equation}
whose radial measure is the Maxwell--Boltzmann law (the $\chi$ distribution with three degrees of freedom)
\begin{equation}\label{eq:Gaussradial}
\dd\rho_{\textup{r}}(r)=\sqrt{\frac{2}{\pi}}\,r^2\e^{-\frac{r^2}{2}}\,\dd r .
\end{equation}
In this case the integral~\eqref{eq:lambdagen} can be computed in closed form.

% % % % % % % % % % % % % % % % % % % % % % % % % % % % % % % % % % % % % % % % %
\begin{thm}[Gaussian cloud]\label{thm:main}
For the Gaussian measure~\eqref{eq:Gauss} the eigenvalues~\eqref{eq:lambdagen} of $\SS$ are
\begin{equation}\label{eq:lambda-formula}
\lambda_\ell = \e^{-M}(-\iu)^\ell j_\ell(\iu M),
\end{equation}
and they are strictly decreasing in $\ell$, $\lambda_0>\lambda_1>\lambda_2>\cdots>0$. In particular $\lambda_\ell$ has multiplicity $2\ell+1$. Moreover
\begin{equation}\label{eq:tr2}
\Tr \bigl(\SS^2\bigr)=\sum_{\ell=0}^{\infty}(2\ell+1)\lambda_\ell^2=\frac{1-\e^{-4M}}{4M}.
\end{equation}
\end{thm}
% % % % % % % % % % % % % % % % % % % % % % % % % % % % % % % % % % % % % % % % %

\begin{figure}[tb]
\centering
\includegraphics{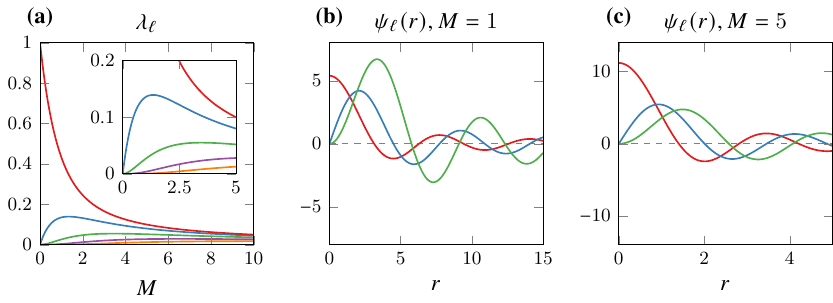}
\caption{(a) First five eigenvalues $\lambda_\ell$, shown from red to orange, as a function of $M$. The inset highlights the small-$M$ asymptotics. (b)--(c) First three radial eigenfunctions $\psi_{\ell}(r)$,  with the same colour coding, for $M=1$ and $M=5$.}
\label{fig:eig}

\end{figure}

\begin{figure}[tp]
\centering
\includegraphics[width=0.19\textwidth]{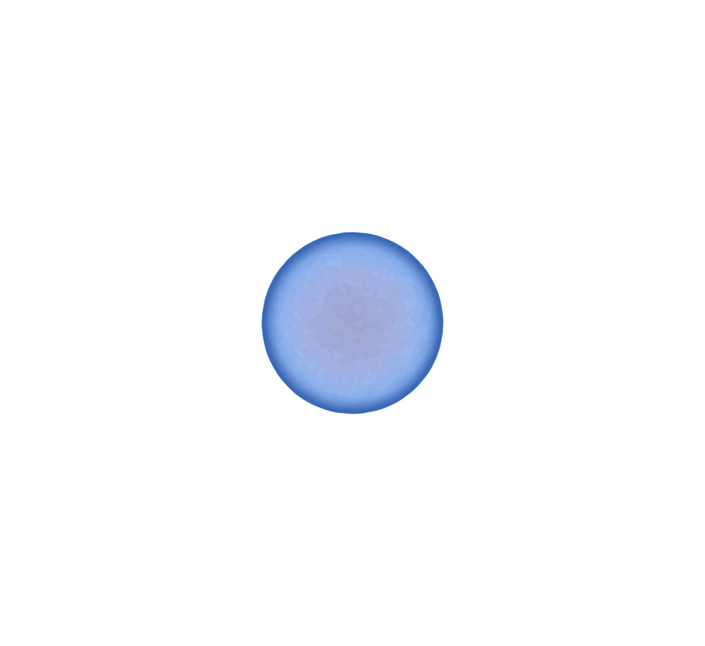}\\[-5pt]
\includegraphics[width=0.19\textwidth]{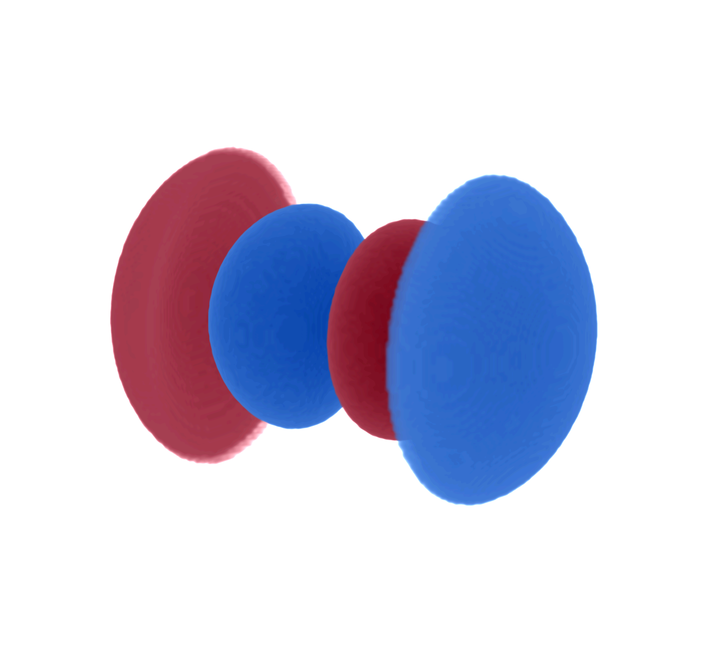}
\includegraphics[width=0.19\textwidth]{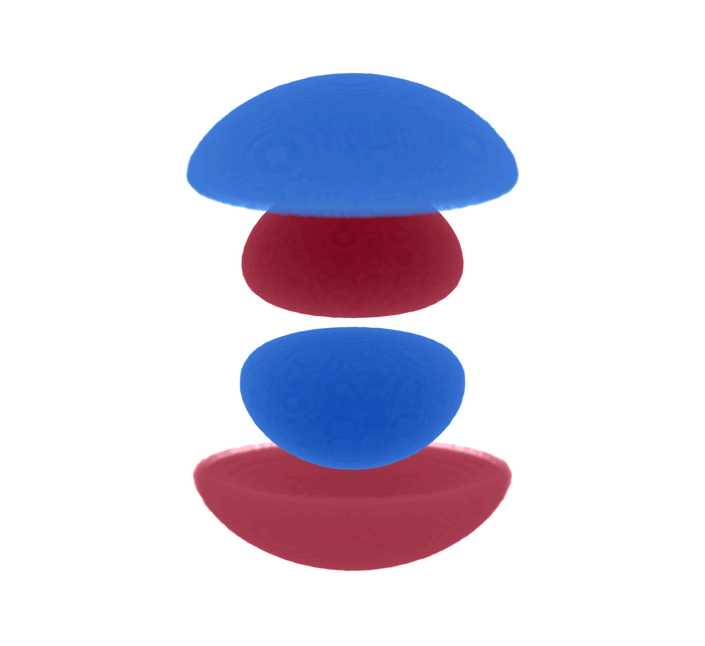}
\includegraphics[width=0.19\textwidth]{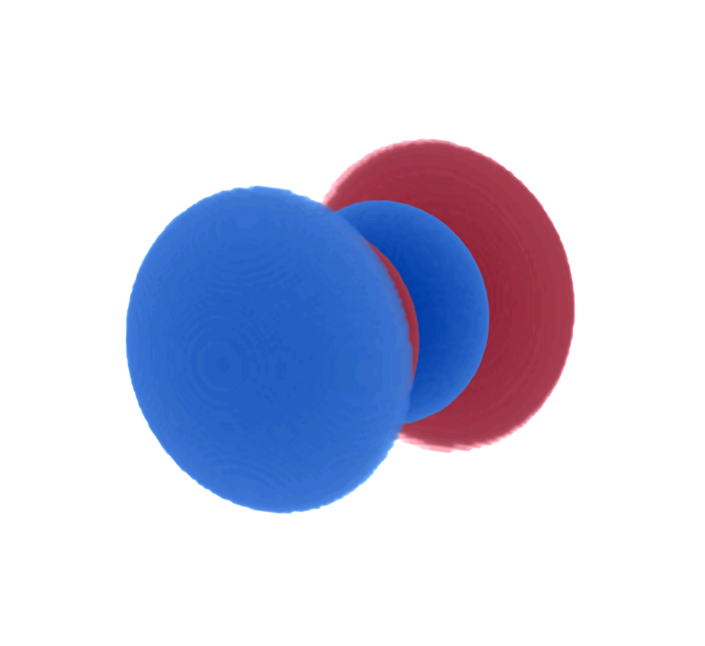}\\[-5pt]
\includegraphics[width=0.19\textwidth]{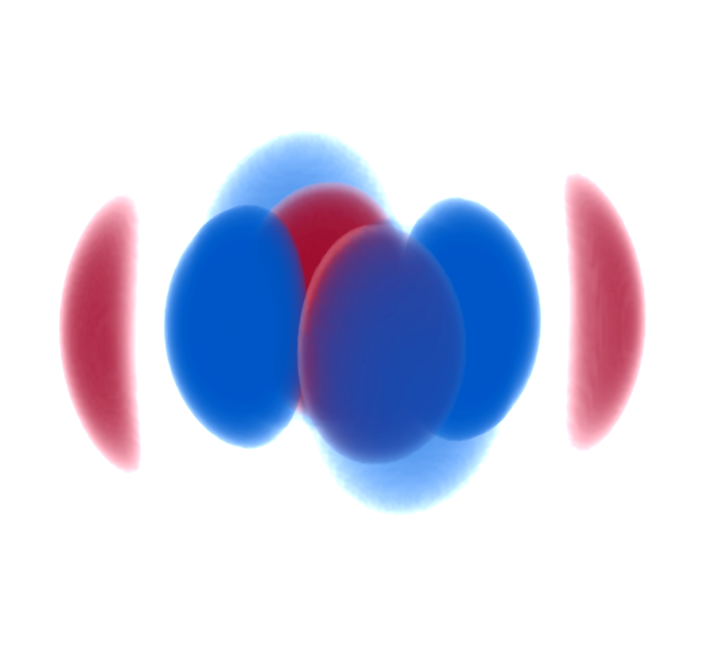}
\includegraphics[width=0.19\textwidth]{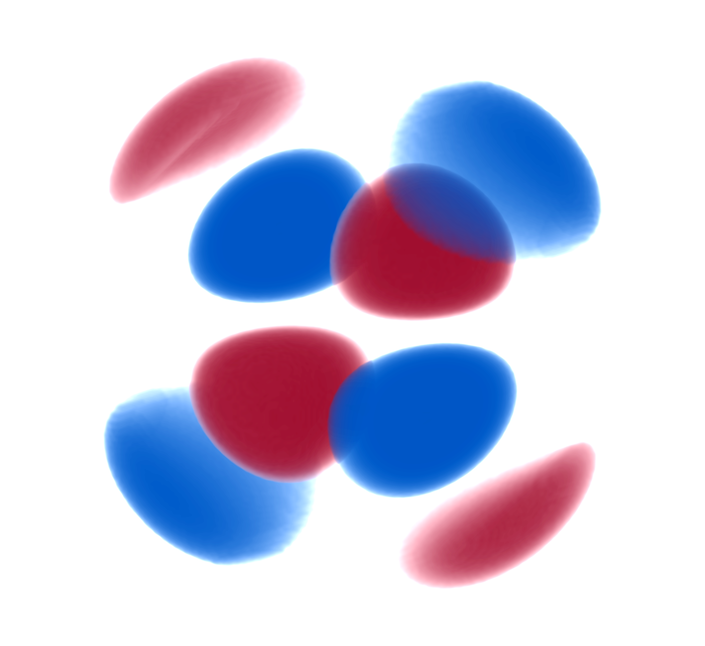}
\includegraphics[width=0.19\textwidth]{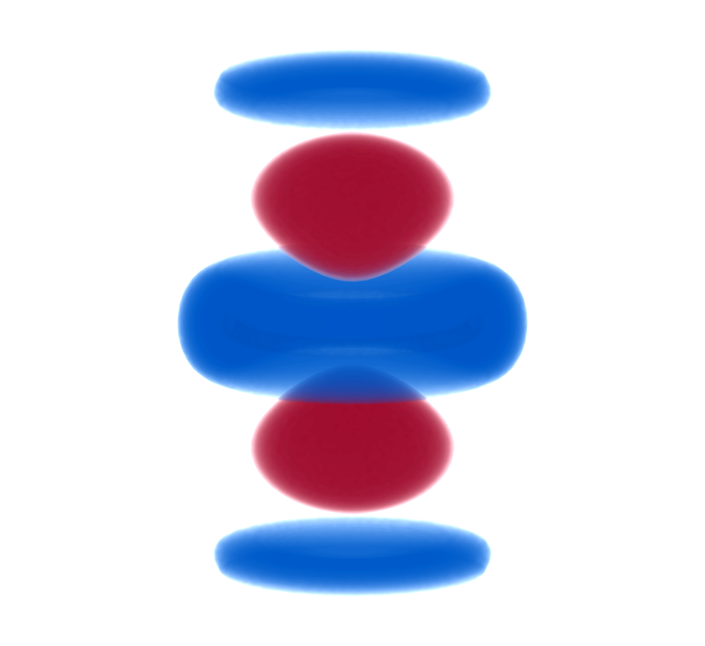}
\includegraphics[width=0.19\textwidth]{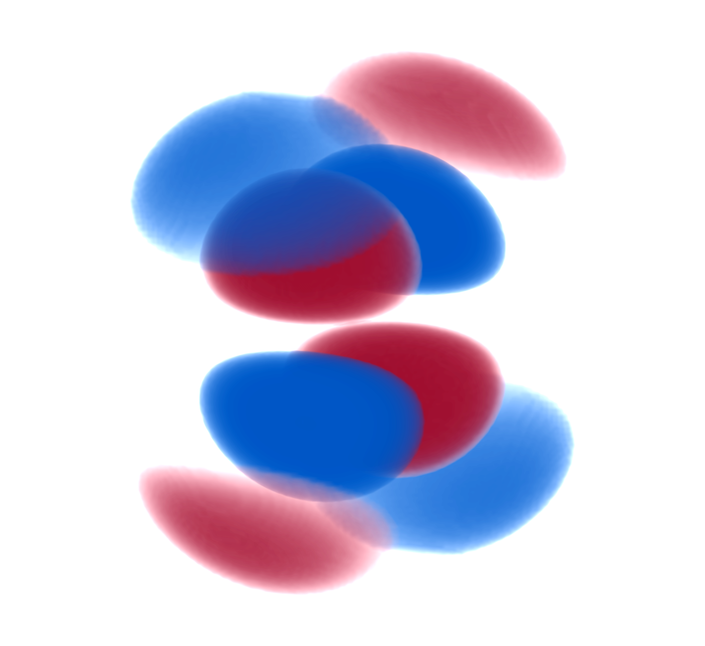}
\includegraphics[width=0.19\textwidth]{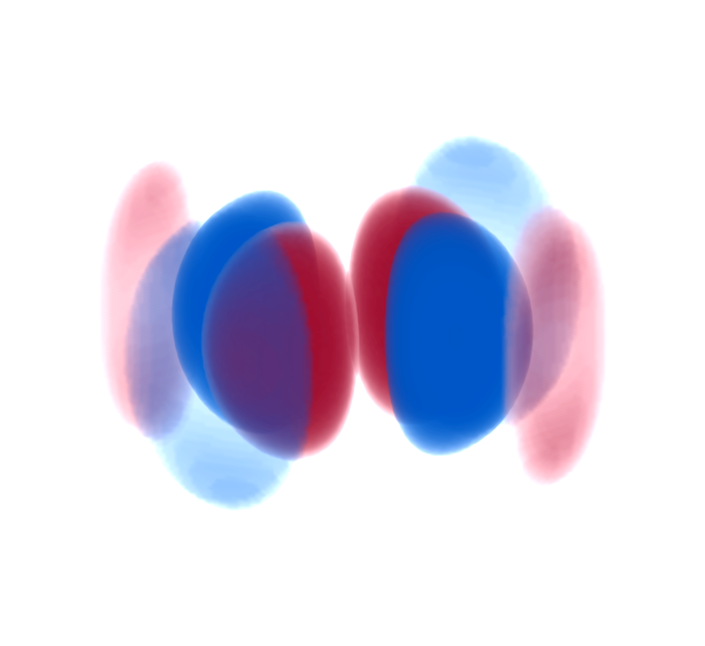}
\caption{Density plot of the eigenfunctions $\Psi_{\ell,m}(x)$ with $M=3$ for $\ell=0,1,2$ (from top to bottom) and $m=-\ell,\dots, \ell$ (from left to right), where the red and blue colours distinguish the positive from the negative sign. In each figure the axes have identical  ranges and orientations.}
\label{fig:eigfunth}
\end{figure}

In Fig.~\ref{fig:eig} we plot the first five eigenvalues of $\mathcal{S}$ as a function of $M$, and the first three radial eigenfunctions 
\begin{equation}
\psi_\ell(r)\coloneq\sqrt{\frac{4\pi}{\lambda_\ell}}\, j_\ell(\sqrt{M}r)
\end{equation}
for two values of $M$. Notice that $(-\iu)^\ell j_\ell(\iu M)$ is a real function of $M$, which can be also expressed in terms of  the modified Bessel function $I_{\ell+1/2}$~\cite[Sec.~10.47]{NIST}, as follows:
\begin{align}\label{eq:modBessel}
 (-\iu)^\ell j_\ell(\iu M)= \sqrt{\frac{\pi}{2M}} I_{\ell+\frac{1}{2}}(M).
\end{align}
In Fig.~\ref{fig:eigfunth} we show the spatial distributions of the full eigenfunctions~\eqref{eq:eigenfunctions}, from the singlet ($\ell=0$) up to the quintuplet ($\ell=2$).

The explicit expression~\eqref{eq:lambda-formula}, together with its representation~\eqref{eq:modBessel} in terms of modified Bessel functions, gives access to the behaviour of the eigenvalues in natural asymptotic regimes. For fixed $\ell$, 
\begin{numcases}
{\lambda_\ell=}
	\dfrac{M^\ell}{(2\ell+1)!!}  \left[1-M+O(M^2)\right], &\text{ as $M\to 0$},\label{eq:asym1}\\[2pt]
    \dfrac{1}{2M}\left[1-\frac{\ell(\ell+1)}{2 M} +O(M^{-2})\right], &\text{ as $M\to \infty$}.\label{eq:asym2}
\end{numcases}
For instance, the first three eigenvalues 
\begin{align*}
\lambda_0&=\e^{-M}\frac{\sinh(M)}{M},\\
\lambda_1&=\e^{-M} \frac{M\cosh(M)-\sinh(M)}{M^2},\\
\lambda_2&=\e^{-M} \frac{-3M\cosh(M)+(3+M^2)\sinh(M)}{M^3},
\end{align*}
have the following asymptotic behaviour as $M\to 0$:
\begin{align*}
\lambda_0= 1-M+\frac{2M^2}{3}+\cdots,\qquad\lambda_1= \frac{M}{3}-\frac{M^2}{3}+\cdots,\qquad\lambda_2= \frac{M^2}{15}+\cdots.
\end{align*}
The two regimes \eqref{eq:asym1}--\eqref{eq:asym2} have direct physical readings:
\begin{itemize}
    \item  In the small-cloud limit $M \to 0$ (cloud size much smaller than the wavelength), only the $\ell=0$ mode survives at leading order, consistently with an isotropic superradiant response (Dicke limit)~\cite{Di54}.
    
    \item In the large-cloud limit $M\to\infty$,
Eq.~\eqref{eq:asym2} gives $\lambda_\ell\sim(2M)^{-1}$
for each fixed $\ell$. To describe the distribution of the total
spectral weight, however, one must consider angular momenta
of order $\sqrt M$. On this scale,
\begin{equation}\label{eq:large-cloud-profile}
    \lim_{M\to\infty}2M\lambda_{\lfloor s\sqrt M\rfloor}
    =\e^{-s^2/2},
    \qquad s\ge0.
\end{equation}
In particular, for every fixed $a>0$,
\begin{equation}\label{eq:large-cloud-weight}
    \lim_{M\to\infty}
    \sum_{\ell=0}^{\lfloor a\sqrt M\rfloor}
    (2\ell+1)\lambda_\ell
    =1-\e^{-a^2/2}.
\end{equation}
Counting multiplicities, these multiplets contain
 about $a^2M$ modes.
Thus a number of modes of order $M$ carries any prescribed
fraction, strictly between zero and one, of the total weight
$\Tr\SS=1$, with decay rates of order $\Gamma N/M$.
The derivation is given in Appendix~\ref{app:derivation}.
\end{itemize} 

Finally, we quantify how the eigenvalues accumulate at zero. For $M$ fixed, the large order asymptotics of the Bessel functions gives
\begin{equation}
	\lambda_{\ell}\sim \dfrac{\e^{-M}}{2\sqrt{2}\,\ell}\Bigl(\dfrac{M\e}{2\ell}\Bigr)^\ell,\qquad \text{ as $\ell\to \infty$} .\label{eq:asym3}
\end{equation}
It is then convenient to introduce the rescaled eigenvalues
\begin{equation}\label{eq:yl}
y_\ell\coloneq -\log\biggl(\e^{M}\Bigl(\frac{2}{M\e}\Bigr)^{\ell}\lambda_\ell\biggr).
\end{equation}
The associated counting function is
\begin{equation}\label{eq:count}
\Ncount(y)\coloneq\sum_{\ell=0}^{\infty}(2\ell+1)\,\bm{1}_{\{y_\ell\le y\}},
\end{equation}
where we count multiplicities.
The small-$\lambda$ asymptotics of the cumulative density of states $\lambda\mapsto\#\{n\colon\lambda_n(\SS)\ge \lambda\}$ is captured by the large-$y$ asymptotics of $\Ncount(y)$, which reads
\begin{equation}\label{eq:countasym}
\begin{split}
  \Ncount(y)&
\sim\biggl(\frac{y}{W_0(y)}\biggr)^2\sim  \Ncount_{\textup{asym}}(y),
\\
\Ncount_{\textup{asym}}(y) &
\coloneq\biggl(\frac{y}{\log(y)-\log(\log (y))+\frac{\log(\log (y))}{\log (y)}}\biggr)^2,\qquad \text{ as $y\to \infty$},  
\end{split}
\end{equation}
where $W_0$ is the principal branch of the Lambert function~\cite{Corless96}. See Fig.~\ref{fig:asym} where the approximation $\Ncount_{\textup{asym}}$, obtained from the first terms of the asymptotic expansion of $W_0$, is plotted. At leading order, Eq.~\eqref{eq:countasym} is equivalent to the $M$-independent law
\begin{equation}\label{eq:countlambda}
\#\{n\colon\lambda_n(\SS)\ge \lambda\}\sim\biggl(\frac{\log(1/\lambda)}{\log\bigl(\log(1/\lambda)\bigr)}\biggr)^2,\qquad \lambda\downarrow0;
\end{equation}
the rescaling~\eqref{eq:yl} removes the (logarithmically smaller) $M$-dependent corrections.

\subsection{Relation to previous work}\label{sec:previous}
The mean-field description of cooperative scattering, the reduction~\eqref{eq:lambdagen} of the spectral problem for spherically symmetric clouds to a family of rank-one radial problems was already noticed in the physics literature~\cite{BPC11,BCKP12, PBC13, Pio23}. In particular,  the eigenvalue formula~\eqref{eq:lambda-formula} for the Gaussian profile appears in papers by Bachelard, Piovella and Courteille~\cite{BPC11,Pio23}; the analogous problem for a uniform sphere was studied in~\cite{SvCh08, FrMa08, SCS10, svidzinsky_sinc_exp, comparison_sinc_exp}. On the mean-field side, our contribution is a complete  spectral analysis of $\SS$ (eigenfunctions, multiplicities, monotonicity, null space, traces, and accumulation of the spectrum at zero). On the random-matrix side, the link between $S_N$ and $\SS$ is inspired by the operator-theoretic approach to kernel matrices developed in statistical learning theory~\cite{RoBeDeVi10} (see also~\cite{CuSm02, SmZh07, CuZh07}) and on the pioneering results of Koltchinskii and Gin\'e on the random matrix approximation of spectra of integral operators~\cite{KoGi00}; the main tools are reproducing kernel Hilbert spaces~\cite{Aronszajn50, StSc12}, the strong law of large numbers in Hilbert spaces~\cite{LedouxTalagrand2011}, and the perturbation theory of linear operators~\cite{Ka76, DaKa70}.

\section{Finite-size effects}\label{sec:comparison} 
In this section we compare the spectral properties of the random matrix $\widetilde{S}_N=S_N/N$, found by numerical diagonalisation, with those of the mean-field integral operator $\SS$ in the Gaussian case (Theorem~\ref{thm:main}).  The eigenvalues $\widetilde{\lambda}_n\coloneq\lambda_n(\widetilde{S}_N)$ are the solution of the eigenvalue equation
\begin{align}
\widetilde{S}_N  v_n =\widetilde{\lambda}_n  v_n, \qquad v_n   =(v_{n,i})_{1\le i\le N},\qquad n=0,\dots,N-1,
\end{align}
where $v_{n,i}$ is the probability amplitude associated with the $i$-th atom in the (random) position $X_i$. 
We analyse the spectrum of $\widetilde{S}_N$ in Sec.~\ref{sec:eigvalue}, devoting Sec.~\ref{sec:eigvec} to investigating the spatial distribution of the eigenvectors.

\subsection{Splitting of the eigenvalues}\label{sec:eigvalue}
\begin{figure}[tp]
\centering
\hspace*{-5pt}
\includegraphics{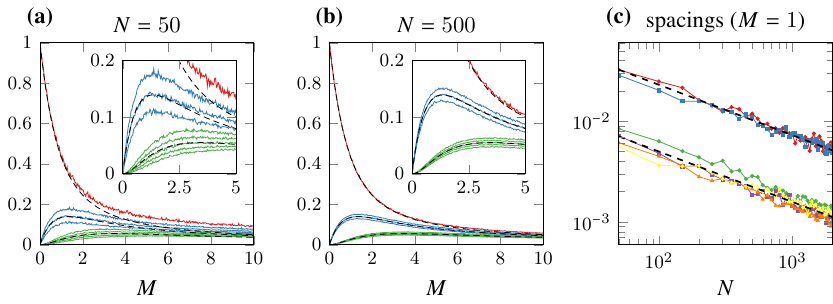}

\caption{(a)--(b) Comparison between the first nine eigenvalues of the matrix $\widetilde{S}_N$, averaged over $20$ realisations, and the eigenvalues $\lambda_0$, $\lambda_1$, $\lambda_2$ of the mean-field operator $\SS$ (dashed black lines) as a function of $M$ and for $N=50$ and $N=500$. (c) Scaling of the spacings $s_n(N)$, averaged over $50$ realisations, as a function of $N$ and for $M=1$: $s_{1}$ (red), $s_{2}$ (blue), $s_{4}$ (green), $s_{5}$ (violet), $s_{6}$ (orange) and $s_{7}$ (yellow). The dashed black curves are proportional to $N^{-1/2}$.}
\label{fig:eignum}
\end{figure}

From Corollary~\ref{cor:convergence}, for large $N$ we expect the spectrum of $\widetilde{S}_N$ to be organised in a \emph{multiplet structure}. Let us group its eigenvalues ${\lambda}_n(\widetilde{S}_N)$ into multiplets by means of the labelling~\eqref{eq:multiplet-index},
\begin{equation}\label{eq:nellm}
    \lambda_{n(\ell,m)}(\widetilde{S}_N),\qquad n(\ell,m)= \ell(\ell+1)+m,
\end{equation}
with $\ell=0,1,\ldots$ and $m=-\ell,\ldots,\ell$. With this notation, Corollary~\ref{cor:convergence} and Theorem~\ref{thm:main} give
\begin{equation}\label{eq:multipletconv}
   \lambda_{n(\ell,m)}(\widetilde{S}_N)\to \lambda_{\ell}\qquad \text{for all $m=-\ell,\ldots,\ell$}, 
\end{equation}
almost surely, so that the $2\ell+1$ eigenvalues of the $\ell$-th multiplet of $\widetilde S_N$ collapse onto the single eigenvalue $\lambda_\ell$ of $\SS$.
Informally,  for large $N$,
\begin{align}
   &\lambda_{n(0,0)}(\widetilde{S}_N) \simeq \lambda_0\\
     \lambda_{n(1,-1)}(\widetilde{S}_N) \simeq  &\lambda_{n(1,0)}(\widetilde{S}_N)  \simeq \lambda_{n(1,1)}(\widetilde{S}_N) \simeq \lambda_1\\
 \lambda_{n(2,-2)}(\widetilde{S}_N) \simeq  \lambda_{n(2,-1)}(\widetilde{S}_N)  \simeq &\lambda_{n(2,0)}(\widetilde{S}_N) \simeq  \lambda_{n(2,1)}(\widetilde{S}_N) \simeq  \lambda_{n(2,2)}(\widetilde{S}_N)\simeq \lambda_2,
\end{align}
and so on.
We start by looking at the dependence of the eigenvalues on the size parameter $M$. In the panels~(a)--(b) of Fig.~\ref{fig:eignum} we compare, as a function of $M$ and for two values of $N$, the first nine eigenvalues of $\widetilde{S}_N$ (averaged over different realisations) and the three largest eigenvalues $\lambda_0,\lambda_1,\lambda_2$ of $\SS$. The figure clearly shows how the eigenvalues $\widetilde{\lambda}_n$ group into the singlet $\widetilde{\lambda}_{n(0,0)}$, the triplet $(\widetilde{\lambda}_{n(1,m)})_{|m|\le1}$ and the quintuplet $(\widetilde{\lambda}_{n(2,m)})_{|m|\le2}$. However, for any finite $N$ the angular degeneracy associated with the quantum number $m$ is broken, and each eigenvalue $\lambda_\ell$ of $\SS$ splits into $2\ell+1$ different eigenvalues of $\widetilde{S}_N$. 
Notice that the plots become  smoother if we increase the number of realisations.

By general results~\cite[Th.~5.1]{KoGi00} (see also~\cite{RoBeDeVi10}), for $N$ sufficiently large the $\ell$-th multiplet is contained, with high probability, in an interval of width $O(N^{-1/2})$ centred at $\lambda_\ell$. 
In panel~(c) of Fig.~\ref{fig:eignum} we plot the spacings 
\begin{align}\label{eq:sj}
s_n(N)=\widetilde{\lambda}_n-\widetilde{\lambda}_{n+1}
\end{align}
for pairs of consecutive eigenvalues belonging to the same multiplet (averaged over realisations), observing the power-law scaling
\begin{equation}\label{eq:spacing-scaling}
     s_n(N)\approx c_n N^{-1/2},
\end{equation}
where the coefficients $c_n$ decrease for higher values of the angular momentum $\ell$. Within the triplet the two mean spacings coincide, $c_1\approx c_2$; within higher multiplets the mean spacings are of the same order but not necessarily equal, and they are symmetric with respect to the centre of the multiplet.

\begin{figure}[tp]
\centering
\includegraphics{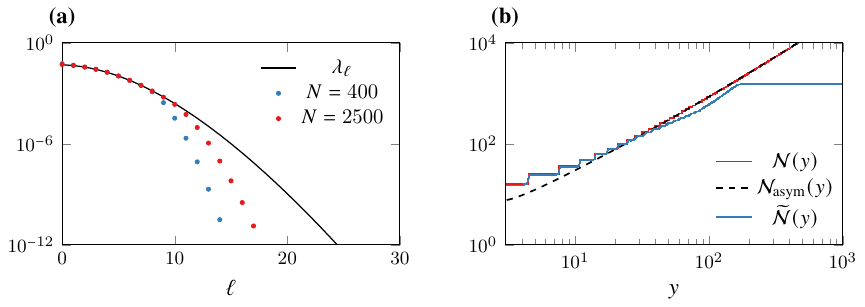}
\caption{(a) Comparison between the eigenvalues $\lambda_\ell$ and $\widetilde{\lambda}_n$ (averaged within each multiplet and over $20$ realisations) as a function of $\ell$ and for $N=400$ and $N=2500$. (b)
Comparison between the (rescaled) counting functions $\Ncount(y)$ of $\SS$ in~\eqref{eq:count}, its asymptotic approximation $\Ncount_{\textup{asym}}(y)$ in~\eqref{eq:countasym} and $\widetilde{\Ncount}(y)$ of $\widetilde{S}_N$ in~\eqref{eq:counttilde} (averaged over $20$ realisations) with $N=2500$.}
\label{fig:asym}
\end{figure}

We finally observe that, although the convergence of the eigenvalues is uniform in absolute terms (Corollary~\ref{cor:convergence}), the \emph{relative} accuracy $|\widetilde{\lambda}_n/\lambda_n(\SS)-1|$ deteriorates for smaller eigenvalues, i.e.\ for multiplets with larger $\ell$ (see~\cite{Br06} for error bounds that scale with the size of the eigenvalues). We show this phenomenon in Fig.~\ref{fig:asym}, where in panel~(a) we plot the multiplet average $(2\ell+1)^{-1}\sum_{m=-\ell}^{\ell} \widetilde{\lambda}_{n(\ell,m)}$ of the eigenvalues as a function of $\ell$, while in panel~(b) we compare the counting function~\eqref{eq:count}, its asymptotics~\eqref{eq:countasym} and the counting function
\begin{equation}\label{eq:counttilde}
\widetilde{\Ncount}(y)\coloneq  \#\biggl\{n\,:\,-\log\biggl(\e^{M}\Bigl(\frac{2}{M\e}\Bigr)^{\ell(n)}\widetilde{\lambda}_n\biggr)\le y\biggr\},
\end{equation}
associated with the eigenvalues of $\widetilde{S}_N$, where $\ell(n)=\lfloor\sqrt{n}\rfloor$ is, as in Eq.~\eqref{eq:ellofn}, the index of the multiplet containing $\widetilde\lambda_n$.

\subsection{Spatial distribution of the eigenvectors}\label{sec:eigvec}

For what concerns the eigenvectors of $\widetilde{S}_N$, Corollary~\ref{cor:eigenfun} implies that for large $N$
\begin{equation}\label{eq:vnPsi}
   \sqrt{N} v_{n,i} \approx \sum_{m=-\ell}^\ell U_{mn}^{(\ell)}     \Psi_{\ell,m}(X_i), 
\end{equation}
for any $n$ in the $\ell$-th multiplet and any $i=1,\dots,N$ (notice that the factor $\sqrt{N}$ is inherited  from the normalisation of the sampling operator $T_N$). 
The matrix $U^{(\ell)}$ aligns the eigenbasis of $\mathcal S$ with that of
$\widetilde S_N$: it specifies which eigenfunction of $\mathcal S$ within the
$\ell$-th multiplet is sampled by each eigenvector. In other words, we expect
each vector $\sqrt N v_n$ with $n$ in the $\ell$-th multiplet to be a discrete
sampling, at the points $X_i$, of the eigenfunction
$\sum_{m=-\ell}^{\ell}U^{(\ell)}_{mn}\Psi_{\ell,m}$, where $U^{(\ell)}$ depends
on the particular realisation of the cloud.

For the triplet, this change of basis can be interpreted, up to eigenvector signs, as a spatial rotation and reconstructed from the dipole moments.
After this alignment, we can compare separately the radial and angular profiles of the empirical eigenvectors $v_n$ with those of the corresponding eigenfunctions $\Psi_{\ell,m}(x)$. The radial component of $\Psi_{\ell,m}(x)$ is obtained by projecting onto the corresponding spherical harmonic:
\begin{equation}\label{eq:radialpart}
\psi_{\ell}(r)=\int_{\mathbb{S}^2} \Psi_{\ell,m}(x) Y_{\ell}^m(\xh ) \,\dd\xh.
\end{equation}

Since the eigenvectors are only known at the random positions $X_i$, we approximate the above angular integral by an average over the atoms lying in a thin spherical shell. By considering the shell indices 
\begin{align*}
b(k)\coloneq\bigl\{i\in\{1,\dots,N\}\colon |X_i|\in[k\epsilon,(k+1)\epsilon)\bigr\}
\end{align*} 
with $k\in \N$ (where $\epsilon>0$ is a fixed shell width), $\psi_{\ell}(r)$ is estimated by
\begin{align}\label{eq:raddiscr}
\psi_{\ell}(r)\approx \frac{4\pi \sqrt{N}}{\# b(k)}\sum_{i\in b(k)} v_{n,i}\, Y_{\ell}^m(\hat{X}_i),
\end{align}
for any $r\in [k\epsilon,(k+1)\epsilon)$, with $n$ in the $\ell$-th multiplet and a suitable quantum number $m$. Here we used that, when $X_i$ is a standard Gaussian in $\R^3$, the direction $\hat X_i$ is uniformly distributed on $\mathbb{S}^2$ and independent of the radius $|X_i|$: the average over the shell approximates the integral with respect to the normalised measure $\dd\xh/(4\pi)$, whence the factor $4\pi$. If the $k$-th shell is empty, i.e.\ if $\#b(k)=0$, we set the estimate equal to zero.
We apply this estimator to the singlet and triplet, using the aligned directions for the latter.

On the other hand, the angular component of $\Psi_{\ell,m}(x)$ can be extracted up to a factor by a radial average,
\begin{align}\label{eq:angpart}
\int_{0}^{\infty} \Psi_{\ell,m}(x)  \,\dd r=\frac{\pi}{\sqrt{ M\lambda_\ell}}\frac{\varGamma(\tfrac{\ell}{2}+\tfrac{1}{2})}{\varGamma(\tfrac{\ell}{2}+1)}\, Y_{\ell}^m(\xh),
\end{align}
where $\varGamma(s)$ is the Euler gamma function~\cite[Eq.~(5.2.1)]{NIST}. Any other radial average gives the same angular profile $Y_\ell^m$, up to a different multiplicative constant; in particular, the binned estimator described below, which averages $\sqrt{N}v_{n,i}$ over the atoms whose direction falls in a given angular bin, corresponds to the radial weight $\dd\rho_{\mathrm r}(r)$ rather than to $\dd r$. The value of the constant is immaterial for Fig.~\ref{fig:l1angular}, which is plotted on a relative colour scale.
Upon introducing a binning of the angles 
\begin{align*}
(\theta,\phi)\in[0,\pi)\times [0,2\pi)
\end{align*}
that parametrise the unit vector, $\xh=\xh(\theta,\phi)$, the discrete estimate of Eq.~\eqref{eq:angpart} is then constructed analogously to Eq.~\eqref{eq:raddiscr}. In the rest of this section we focus on the singlet and triplet eigenvectors.

\begin{figure}[tp]
\hspace*{-8pt}
\includegraphics{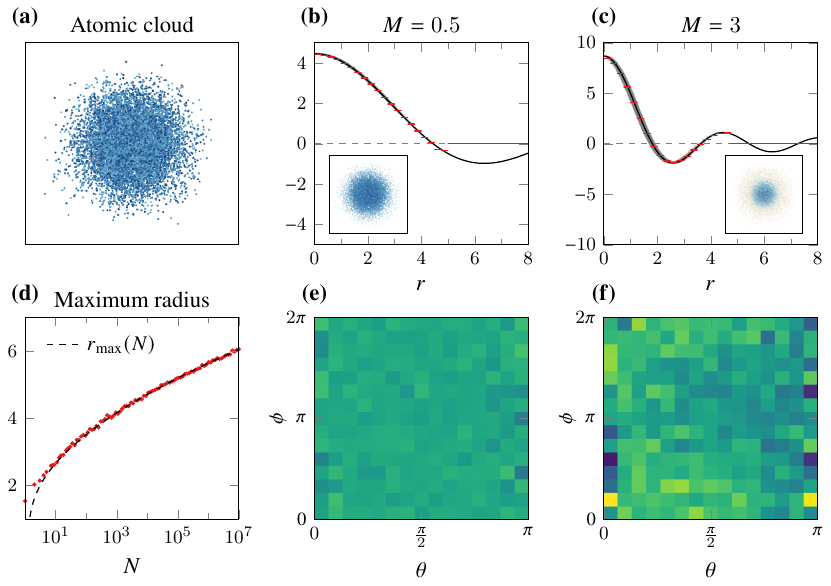}
\caption{(a) Typical  atomic cloud with $N=10^4$ atoms. (b)--(c) Radial distribution of $(v_{0,i})_{1\le i\le N}$, with $N=10^4$, for $M=0.5$ and $M=3$; the gray points have coordinates $(|X_i|,4\pi\sqrt{N}  v_{0,i} Y_0^0(\hat{X}_i))$, whereas the red and black lines represent respectively the discrete estimate~\eqref{eq:raddiscr} and the analytical expression $\psi_{0}(r)$. The insets are similar to panel~(a), but each atom is illuminated with intensity proportional to its excitation probability and colour (blue or red) related to the sign of its excitation amplitude. (d) Maximum radius  populated by $N$ random Gaussian points in $\R^3$, averaged over $100$ realisations. (e)--(f) Angular distribution of the eigenvectors in panels~(b)--(c).} 
\label{fig:l0radial}
\end{figure}

\subsubsection{Singlet state}
For the singlet $\ell=0$, Eq.~\eqref{eq:vnPsi} implies that the vector $\sqrt{N} v_0$ is already a discrete sampling  of the eigenfunction $\Psi_{0,0}(x)$ evaluated at the points $X_i$, up to a global sign given (for large $N$) by $U^{(0)}=\pm1$.
This follows from the fact that the singlet eigenstate is spherically symmetric.  In Fig.~\ref{fig:l0radial} we compare $\sqrt{N}v_0$ with $\Psi_{0,0}(x)$, observing a very good agreement of both the radial distribution and the \emph{flat} angular distribution. 

The most visible finite-size effect in these plots is that the radial distribution is populated up to a maximum (random) radius, see in particular the red lines in panels~(b)--(c) of Fig.~\ref{fig:l0radial}. By exploiting this effect, for a given $N$ one could adjust the value of $M$ in order to control how many lobes of the eigenfunctions are populated: in panel~(b), for example, only the innermost lobe (in blue) is populated, whereas in panel~(c) also the outer lobe (in red) is fully populated. Let $R_{\max,N}$ be the radius of the smallest ball centred at the origin containing the whole cloud.   In Appendix~\ref{app:radius} we include a proof that for cloud of $N$ Gaussian points in $\R^3$, the mean of $R_{\max,N}$ has the $N\to\infty$ asymptotics 
\begin{align}
\mathbb{E}R_{\max,N}&=r_{\textup{max}}(N)
+o\bigl((\log N)^{-1/2}\bigr),
\nonumber\\
    r_{\textup{max}}(N)&=\sqrt{2\log (N)}+\frac{1}{2}\frac{\log(\log (N))}{\sqrt{2\log (N)}}+\frac{\gamma_{\textup{EM}}+\tfrac{1}{2}\log(\tfrac{4}{\pi})}{\sqrt{2\log (N)}},
\end{align}
where $\gamma_{\textup{EM}}= 0.577...$ is the Euler--Mascheroni constant. For an illustration, see Fig.~\ref{fig:l0radial} panel~(d). In particular, the value $r_\textup{max}(10^4)\approx 4.7$ is consistent with the numerical results in Fig.~\ref{fig:l0radial} panels~(b)--(c).

\subsubsection{Triplet states}\label{sec:triplet}
Unlike the singlet eigenvector $v_0$, the triplet eigenvectors $v_1$, $v_2$ and $v_3$ are not spherically symmetric. Each  random realisation of these eigenvectors appears  hence as a rotated copy of the analytical eigenfunctions $\Psi_{1,m}(x)$. As it turns out, we can estimate this rotation  directly from the matrix data by using the dipole moments of the atomic cloud, and undo the rotation before comparing the eigenvectors with the eigenfunctions. 
For higher order multiplets, an analogous reconstruction would involve higher multipole moments and would determine both the orientation and the intrinsic angular shape of the eigenfunctions.

Analogously to the $p$-orbitals of the hydrogen atom, indeed, the triplet eigenvectors are associated with a non-vanishing dipole moment 
 \begin{align}
 d_n=\sum_{i=1}^N X_i\, v_{n,i},&&n=1,2,3.
 \end{align}
 In the numerical experiments we find that, for each realisation, the dipole moments $d_n$ are randomly oriented and approximately mutually orthogonal. We thus define the matrix 
 \begin{align}
 R=\mat{\hat{d}_1^\intercal \\[2pt] \hat{d}_2^\intercal\\[2pt] \hat{d}_3^\intercal}, \qquad \hat{d}_n=\frac{d_n}{|d_n|},
 \end{align}
to align the dipole directions with the Cartesian axes
asymptotically. Each eigenvector $v_n$ is defined up to a sign;
changing its sign also changes the sign of the $n$-th row of $R$
and preserves the reconstruction formula~\eqref{eq:vnR} below.
We choose the eigenvector signs so that $\det R>0$ whenever
$R$ is nonsingular. Proposition~\ref{prop:UR} below implies
$RR^\intercal\to I$ almost surely, so $R$ is nonsingular
for all sufficiently large $N$ and is asymptotically a
proper rotation. 
 We also define the  bijection 
 \begin{equation}
  \sigma\colon \{1,2,3\}\to\{-1,0,1\} ,\qquad    \sigma(1)=1,\qquad \sigma(2)=-1,\qquad \sigma(3)=0,
 \end{equation}
 between the Cartesian index $n$ and the quantum number $m$. 
 This specific choice originates from the relation $Y_1^{\sigma(n)}(\xh)= \xh_n \sqrt{3/(4\pi)}$, with $n=1,2,3$, between the real spherical harmonics $Y_1^m(\xh)$ and the Cartesian components of the unit vector $\xh=(\xh_1,\xh_2,\xh_3)$. Explicitly,
  \begin{align}
  \label{eq:sph_harm_ell1}
 Y_1^{-1}(\theta,\phi)=\sqrt{\frac{3}{4\pi}}\sin\theta\sin\phi,&&
 Y_1^{0}(\theta,\phi)=\sqrt{\frac{3}{4\pi}}\cos\theta,&&
 Y_1^{1}(\theta,\phi)=\sqrt{\frac{3}{4\pi}}\sin\theta\cos\phi,
 \end{align}
 For large $N$ the matrix 
 \begin{equation*}
     (R_{\sigma^{-1}(m),\sigma^{-1}(m')})_{-1\le m,m'\le 1}=\mat{ 
     R_{2,2} & R_{2,3} & R_{2,1} \\
     R_{3,2} & R_{3,3} & R_{3,1}\\
     R_{1,2} & R_{1,3} & R_{1,1}}
 \end{equation*}
is asymptotically the representation matrix of a spatial
rotation in the real $\ell=1$ spherical-harmonic basis,
i.e.\ the real counterpart of a Wigner $D$-matrix
\cite{BlFlBe97,PinHog07}. Accordingly,
 \begin{equation}\label{eq:WignerTrick}
 \sum_{m'=-1}^{1} R_{\sigma^{-1}(m),\sigma^{-1}(m')} \Psi_{1,m'}(X_i)\approx \Psi_{1,m}(RX_i).
 \end{equation} 
Moreover, the overlap matrix $U^{(1)}$ can be reconstructed
asymptotically from the dipole directions, as follows.
  \begin{prop}\label{prop:UR}
 Almost surely, as $N\to\infty$,
 \begin{equation}\label{eq:UR}
     U_{mn}^{(1)} - R_{n,\sigma^{-1}(m)} \to 0
 \end{equation}
 for any $n=1,2,3$ and $|m|\le 1$.
  \end{prop} 
Using Eqs.~\eqref{eq:WignerTrick}--\eqref{eq:UR} to simplify Eq.~\eqref{eq:vnPsi} for $\ell=1$ we finally obtain that
\begin{align}\label{eq:vnR}
   \sqrt{N} v_{n,i} \approx \Psi_{1,\sigma(n)}(RX_i)
\end{align}
for any $n=1,2,3$.  In practice, we compare the maps
\begin{equation*}
RX_i \mapsto \sqrt{N}v_{n,i}\qquad\text{and}\qquad  x\mapsto  \Psi_{1,\sigma(n)}(x),
\end{equation*}
i.e., we rotate all the points of the cloud by $R$ (which approximately maps each $\hat d_n$ onto the $n$-th Cartesian axis) before comparing the eigenvectors with the eigenfunctions.  We implicitly perform this operation in the following Figs.~\ref{fig:l1radial}--\ref{fig:l1angular}. 

\begin{figure}[tp]
\hspace*{-8pt}
\includegraphics{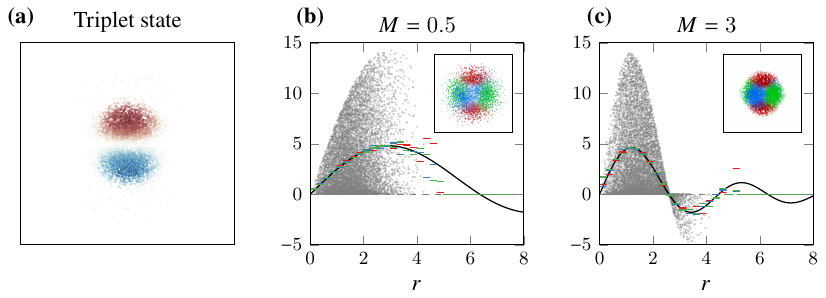}

\caption{(a) Typical spatial distribution of a triplet eigenvector, for $N=10^4$ and $M=0.5$, where the blue and red colours depict opposite signs of the excitation amplitude. (b)--(c) Same plot of Fig.~\ref{fig:l0radial}, panels~(b)--(c), for $(v_{n,i})_{1\le i\le N}$, where $n=1,2,3$ is represented respectively in red, blue and green.} 
\label{fig:l1radial}
\end{figure}

 In  Fig.~\ref{fig:l1radial} we analyse the radial distributions, finding again a good agreement with the mean-field eigenfunctions. Close to the maximum radius $r_\textup{max}$, however, few atoms are available and the angular average fluctuates more. Moreover, the envelope of the gray points is asymptotically $3\psi_1(r)$: indeed, their ordinates are $4\pi\sqrt{N}v_{n,i}Y_1^m(\hat X_i)\approx4\pi\psi_1(|X_i|)\,|Y_1^m(\hat X_i)|^2$ with $m=\sigma(n)$, and
 \begin{align*}
4\pi\max_{\xh\in\mathbb{S}^2} |Y_1^m(\xh)|^2=3=3\int_{\mathbb{S}^2} |Y_1^m(\xh)|^2 \dd\xh
 \end{align*}
 for any $m=-1,0,1$. In Fig.~\ref{fig:l1angular} we finally compare the angular distributions with the $\ell=1$ real spherical harmonics~\eqref{eq:sph_harm_ell1}
 observing a good agreement.

\begin{figure}[tp]
\centering
\includegraphics{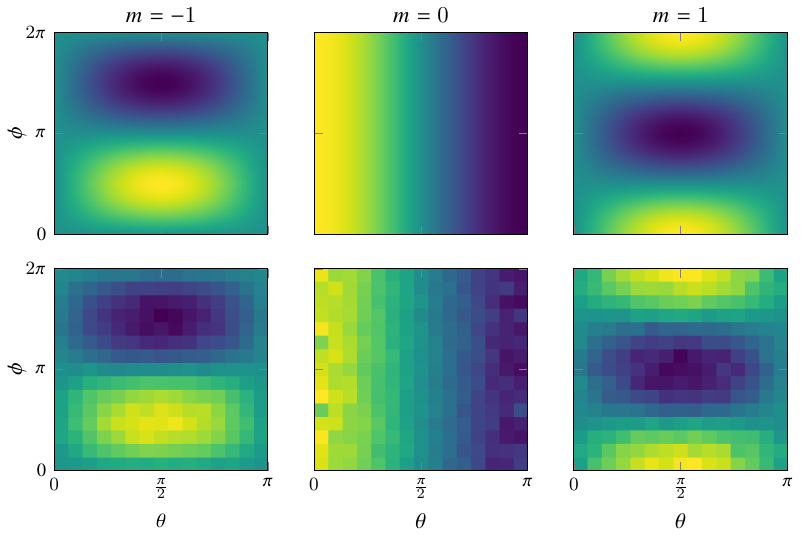}

\caption{ Angular distribution of the real spherical harmonics $Y_1^m(\xh)$ (top row), from $m=-1$ (left) to $m=1$ (right), and of $(v_{n,i})_{1\le i\le N}$ (bottom row) for $n=2$ (left), $n=3$ (centre), and $n=1$ (right),  with $N=10^4$ and $M=0.5$; brighter colours correspond to higher values.} 
\label{fig:l1angular}
\end{figure}

\section{Proofs}\label{sec:proofs}

\subsection{Kernel operators and their empirical approximations}\label{sec:RKHS}

Let $\nu$ be a probability measure on $\R^d$, $d\ge1$,
set $E=\operatorname{supp}\nu$, and let
\begin{equation}
 L^2(\nu)\coloneq L^2(\R^d,\dd\nu)   
\end{equation}
be the Hilbert space of square-integrable complex functions with inner product
\begin{equation}
 \langle \psi|\varphi\rangle_{L^2(\nu)}
=
\int_{\R^d}\overline{\psi(x)}\varphi(x)\,\dd\nu(x).   
\end{equation}

\paragraph{\textbf{The integral operator on $L^2(\nu)$}}
Let $K\colon \R^d\times\R^d\to\C$ satisfy
\begin{enumerate}
\item $K$ is continuous;
\item $K$ is bounded: $|K(x,y)|\le\kappa$ for all $x,y\in\R^d$, for some $\kappa>0$ ;
\item $K$ is Hermitian: $K(x,y)=\overline{K(y,x)}$;
\item $K$ is nonnegative definite:
\begin{equation}
    \sum_{i,j=1}^n\overline{c_i}K(x_i,x_j)c_j\ge0
\end{equation}
for all $n\ge1$, $x_1,\dots,x_n\in\R^d$, and $c_1,\dots,c_n\in\C$.
\end{enumerate}
In particular, $0\leq K(x,x) \leq \kappa$ for all $x\in\R^d$.

Define the associated integral operator $\mathcal K$ on $L^2(\nu)$ by
\begin{equation}
  (\mathcal K \psi)(x) = \int_{\R^d}K(x,y) \psi(y)\,\dd\nu(y), \qquad x\in E.
  \label{eq:intKdef}
\end{equation}

Since $|K(x,y)|\le\kappa$ and $\nu$ is a probability measure,   $K\in L^2(\nu\otimes\nu)$ and  $\mathcal K$ is Hilbert--Schmidt, hence compact. The Hermiticity and nonnegative definiteness of $K$ imply that the operator $\mathcal{K}$ is self-adjoint and nonnegative. Moreover,
\begin{equation}
    \|\mathcal{K}\|_{B(L^2(\nu))} \leq \kappa.
\end{equation}

The spectral theorem  for compact self-adjoint operators therefore applies: The nonzero spectrum of $\mathcal K$ consists of a finite or countable family of positive eigenvalues $\{\lambda_n\}_{n\ge0}$, repeated according to multiplicity, with zero as the only possible accumulation point. 
Let $\{u_n\}_{n\ge0}$ be a corresponding orthonormal basis of $(\ker \mathcal{K})^\perp$. Then,
\begin{equation}
 \mathcal K \psi
=
\sum_{n\geq 0}\lambda_n
\langle u_n|\psi\rangle_{L^2(\nu)}
u_n, \qquad \psi\in L^2(\nu) ,  
\label{eq:spectraldecK}
\end{equation}
with convergence in $L^2(\nu)$. Moreover,
\begin{equation}
K(x,y)
=
\sum_{n\geq 0}
\lambda_n
u_n(x)\overline{u_n(y)}    
\end{equation}
with convergence in $L^2(\nu\otimes\nu)$. The eigenvalue and eigenfunction families, and the corresponding
sums, are understood to be finite when $\mathcal K$ has finite rank.

Each eigenfunction $u_n$ has a unique bounded continuous representative on $E$.
Indeed, from  $\mathcal{K}u_n = \lambda_n u_n$, one gets
\begin{equation}
   u_n(x)
=
\frac{1}{\lambda_n}
\int K(x,y)u_n(y)\,\dd\nu(y), \qquad x\in E.
\end{equation}
Continuity follows by dominated convergence.
Moreover,
\begin{equation}
    |u_n(x)|\leq \frac{\kappa}{\lambda_n}
\int |u_n(y)|\,\dd\nu(y) \leq \frac{\kappa}{\lambda_n} \|u_n\|_{L^2(\nu)}.
\end{equation}

\paragraph{\textbf{The canonical range space  $\mathcal{H}_K$}}

Let $\mathcal K^{1/2}$ denote the nonnegative square root of the integral operator $\mathcal K$ in~\eqref{eq:intKdef}. 
We get the orthogonal decomposition $L^2(\nu)=\ker{\mathcal{K}} \oplus (\ker\mathcal K)^\perp$, with the family of eigenfunctions $\{u_n\}_{n\geq 0}$ in~\eqref{eq:spectraldecK} being an orthonormal basis of $(\ker\mathcal K)^\perp$.
Define the  space
\begin{equation}
    \mathcal H_{K} \coloneq \Ran(\mathcal K^{1/2})
=
\left\{ \mathcal K^{1/2} \psi : \psi \in L^2(\nu)\right\},
\label{eq:HKdef1}
\end{equation}
with inner product
\begin{equation}
    \langle  f |  g \rangle_{\mathcal{H}_K} \coloneq\langle \mathcal{K}^{-1/2} f | \mathcal{K}^{-1/2} g \rangle_{L^2(\nu)},
    \label{eq:HKdef2}
\end{equation}
for $f,g\in \mathcal{H}_K$, where $\mathcal K^{-1/2}$ denotes the inverse of
$\mathcal K^{1/2}$ restricted to $(\ker\mathcal K)^\perp$.

The Hilbert space $(\ker\mathcal K)^\perp$ can  be canonically identified with $\mathcal H_K$ via the unitary map
\begin{equation}
    U\coloneq\mathcal K^{1/2}\big|_{(\ker\mathcal K)^\perp} \colon (\ker\mathcal K)^\perp \longrightarrow \mathcal H_K ,
    \label{eq:canonical}
\end{equation}
which in turn shows that $\mathcal{H}_K$ is indeed a separable Hilbert space.

Notice that 
$\mathcal{H}_K$ is continuously embedded in $L^2(\nu)$  via the inclusion map $\mathcal{H}_K \xhookrightarrow{} L^2(\nu)$, since
\begin{equation}
    \|f\|_{L^2(\nu)} \leq \|\mathcal{K}^{1/2}\|
    \,\|f \|_{\mathcal{H}_K},
\end{equation}
for all $f\in\mathcal{H}_K$. Moreover, $\mathcal{H}_K$ is dense in $(\ker\mathcal{K})^\perp$.

The space $\mathcal H_K$ can be identified 
with the
reproducing kernel Hilbert space~\cite{Aronszajn50} associated with $K$ on $E=\operatorname{supp}\nu$: the inclusion of the latter into $L^2(\nu)$ is injective, because its elements are continuous functions on $E$, and its range is $\Ran(\mathcal K^{1/2})$, with the same norm; see, e.g.,~\cite{CuSm02, StSc12}.
In particular, $K(\cdot,x)\in\mathcal H_K$ for every $x\in E$,
and
\begin{equation}
    f(x)=\langle K(\cdot,x)|f\rangle_{\mathcal H_K},
    \qquad f\in\mathcal H_K.
    \label{eq:repprop}
\end{equation}
This identity is called the reproducing property,
and implies that
\begin{align}\label{eq:repprop2}
    &|f(x)| \leq \sqrt{K(x,x)} \|f \|_{\mathcal{H}_K}\leq \sqrt{\kappa} \|f \|_{\mathcal{H}_K}, 
\nonumber\\
&|f(x)-f(y)| \leq  \|K(\cdot,x)- K(\cdot,y)\|_{\mathcal{H}_K}\|f \|_{\mathcal{H}_K}. 
\end{align}
Therefore, the continuity and boundedness of $K$ imply
that every element of $\mathcal H_K$ has a unique
bounded continuous representative on $E$, satisfying
\begin{equation}
    \sup_{x\in E}|f(x)|
    \leq\sqrt{\kappa}\,\norm{f}_{\mathcal H_K}.
\end{equation}

Under the identification~\eqref{eq:canonical}, any operator $A$ on $(\ker\mathcal K)^\perp$ corresponds to the operator
\begin{equation}\label{eq:AK}
    A_K = U A U^{-1}
\end{equation}
on $\mathcal H_K$; in particular, $A$ and $A_K$ are unitarily equivalent.

Since $\mathcal{K}$ commutes with $\mathcal{K}^{1/2}$, the transported operator $\mathcal{K}_K$ is simply the restriction of the integral expression~\eqref{eq:intKdef} to $\mathcal{H}_K$:
\begin{equation}\label{eq:Kkaction}
  (\mathcal K_K f)(x) = \int_{\R^d}K(x,y) f(y)\,\dd\nu(y), \qquad f\in\mathcal{H}_K, \qquad  x\in E.
\end{equation}
Due to this useful property, we  denote it by
$\mathcal K$ whenever no confusion can arise.

\paragraph{\textbf{Empirical operators and kernel matrices}}
Let $X_1,X_2,\dots$ be i.i.d.\ $\R^d$-valued random variables with law $\nu$. For  $N\geq1$, define the random matrices
\begin{equation}
    K_N\coloneq\bigl(K(X_i,X_j)\bigr)_{i,j=1}^N, 
\qquad
\widetilde K_N\coloneq\frac{1}{N} K_N.
\end{equation}
A question largely addressed in the literature is to what extent the rescaled random matrix $\widetilde{K}_N$
(and the corresponding eigenvalues and eigenvectors) is close to the integral operator $\mathcal{K}$ (and the corresponding eigenvalues, eigenfunctions)~\cite{KoGi00, Br06, SmZh07, RoBeDeVi10}. 
The first difficulty in relating $\mathcal{K}$ and $\widetilde{K}_N$ is that they operate on different spaces. By
construction, $\mathcal{K}$ is an operator on the functional space $L^2(\nu)$, or on $\mathcal{H}_K$,
 while $\widetilde{K}_N$ is a finite dimensional matrix.

 On $\mathcal{H}_K$ define the sampling operator
\begin{equation}
  T_N\colon \mathcal H_K \to \C^N, 
\qquad
(T_N f)_i \coloneq \frac{1}{\sqrt{N}} f(X_i), \quad i=1,\dots,N,  
\end{equation}
which is well defined almost surely using the unique
continuous representative of $f$ on $E$, since
$X_i\in E$ almost surely, and is bounded, since
\begin{equation}
    \|T_N f\|^2_{\C^N} = \frac{1}{N}\sum_{i=1}^N |f(X_i)|^2 \leq \kappa \|f\|^2_{\mathcal{H}_K}.
\end{equation}
By using the reproducing property~\eqref{eq:repprop}, $T_N$ can also be written as
\begin{equation}
  (T_N f)_i = \frac{1}{\sqrt{N}} \langle  K(\cdot,X_i) |f\rangle_{\mathcal H_K}.
\end{equation}
Its adjoint $T_N^* \colon \C^N \to \mathcal H_K$ is given by
\begin{equation}
 (T_N^* v)(x) = \frac{1}{\sqrt{N}} \sum_{i=1}^N v_i \, K(x,X_i), \qquad x\in E,
\qquad v = (v_1,\dots,v_N) \in \C^N.
\end{equation}
Indeed, for all $f \in \mathcal H_K$ and $v \in \C^N$,
\[
\langle T_N f| v \rangle_{\C^N}
=
\sum_{i=1}^N \overline{(T_N f)_i} v_i
=
\sum_{i=1}^N \overline{\frac{1}{\sqrt{N}} \langle  K(\cdot,X_i) | f\rangle_{\mathcal H_K}} \, v_i
=
\Bigl\langle f\Big| \frac{1}{\sqrt{N}} \sum_{i=1}^N v_i K(\cdot,X_i) \Bigr\rangle_{\mathcal H_K},
\]
which identifies $T_N^*$.

Now, on $\mathcal{H}_K$ define the \emph{empirical operator} as
\begin{equation}
    \widehat{\mathcal K}_N = T_N^* T_N \colon \mathcal H_K \to \mathcal H_K.
\end{equation}
It satisfies, for any $f \in \mathcal H_K$,
\begin{equation}
(\widehat{\mathcal K}_N f)(x)
=
\frac{1}{N} \sum_{i=1}^N K(x,X_i)f(X_i) , \qquad x\in E.
\label{eq:empirical}
\end{equation}
It is immediate to show that the operator
\begin{equation}
  T_N T_N^* \colon \C^N \to \C^N  
\end{equation}
acts as
\begin{equation}
    (T_N T_N^* v)_i
=
\frac{1}{N} \sum_{j=1}^N K(X_i,X_j) v_j,
\end{equation}
that is,
\begin{equation}
    T_N T_N^* = \widetilde K_N = \frac{1}{N} (K(X_i,X_j))_{i,j=1}^N,
\end{equation}
the random matrix introduced above.

Since $\widehat{\mathcal K}_N = T_N^* T_N$ and $\widetilde K_N = T_N T_N^*$, the two operators have the same nonzero eigenvalues (counted with multiplicity). 
More precisely, if $f \in \mathcal H_K$ is a normalised eigenfunction of $\widehat{\mathcal K}_N$,
$\widehat{\mathcal K}_N f = \lambda f$,
with eigenvalue $\lambda>0$, 
then
\begin{equation}
   v = \frac{1}{\sqrt{\lambda}}T_N f \in \C^N 
\end{equation}
is a normalised eigenvector of $\widetilde K_N$ with the same eigenvalue. Conversely, if $v\in\C^N$ is normalised and $\widetilde K_N v = \lambda v$, with $\lambda>0$, then
\begin{equation}
    f=\frac{1}{\sqrt{\lambda}} (T_N^* v) \in \mathcal{H}_K
\end{equation}
is a normalised eigenfunction of $\widehat{\mathcal{K}}_N$ with the same eigenvalue.

In short, the spectral properties of the  matrix $\widetilde K_N$ may be studied through the operator $\widehat{\mathcal K}_N$, which acts on the same Hilbert space $\mathcal{H}_K$ as $\mathcal K$.

\paragraph{\textbf{Almost sure convergence}}

The reproducing kernel property~\eqref{eq:repprop} can be read in the following way. For any $x\in E$, the function
\begin{equation}
    k_x \coloneq K(\cdot, x)
\end{equation}
belongs to the Hilbert space $\mathcal{H}_K$, and one gets
\begin{equation}
    f(x) = \langle k_x | f \rangle_{\mathcal{H}_K}, \qquad f\in\mathcal{H}_K.
\end{equation}
Therefore, the empirical operator~\eqref{eq:empirical} reads
\begin{equation}
\widehat{\mathcal K}_N f
=
\frac{1}{N} \sum_{i=1}^N k_{X_i} f(X_i) = \frac{1}{N} \sum_{i=1}^N  k_{X_i}\langle k_{X_i} | f \rangle_{\mathcal{H}_K},
\end{equation}
that is, in Dirac notation,
\begin{equation}
\widehat{\mathcal K}_N 
=
\frac{1}{N} \sum_{i=1}^N   | k_{X_i} \rangle \langle k_{X_i}|,
\label{eq:empDirac}
\end{equation}
where $|g\rangle\langle h| f\coloneq g \langle h | f \rangle_{\mathcal{H}_K}$.
Analogously, from~\eqref{eq:Kkaction} one gets
\begin{equation}
    \mathcal{K} f = \int K(\cdot,x)\, f(x)\, \dd\nu(x) =
    \int k_x\, \langle k_{x} | f \rangle_{\mathcal{H}_K}\, \dd\nu(x),
\end{equation}
that is
\begin{equation}
    \mathcal{K} = 
    \int |k_x\rangle\langle k_{x} | \, \dd\nu(x) = \mathbb{E} \bigl[|k_X\rangle\langle k_X |\bigr],
\label{eq:KDirac}
\end{equation}
with the integral being well defined in the trace-class norm, because $x\mapsto |k_x\rangle\langle k_x|$ is continuous in trace norm and
\begin{equation}\label{eq:trnorm}
    \||k_x\rangle\langle k_x|\|_1 = \|k_x\|^2_{\mathcal{H}_K}=K(x,x)\leq \kappa. 
\end{equation}

The rank-one representations~\eqref{eq:empDirac} and~\eqref{eq:KDirac} allow a direct probabilistic comparison of the empirical operators $\widehat{\mathcal K}_N $ and the integral operator $\mathcal{K}$.

\begin{thm}[Almost sure convergence of empirical kernel operators]
\label{thm:as-normcongergence}
Let $K:\R^d \times \R^d \to \C$ be a bounded, continuous, Hermitian, and nonnegative definite kernel, 
let $\nu$ be a probability measure on $\R^d$,
set $E=\operatorname{supp}\nu$, and let $\mathcal{H}_K$ be the associated Hilbert space~\eqref{eq:HKdef1}--\eqref{eq:HKdef2}.  Let $(X_i)_{i\ge1}$ be i.i.d.\ with law $\nu$, and define operators on $\mathcal{H}_K$ by
\[
(\widehat{\mathcal K}_N f)(x) = \frac{1}{N}\sum_{i=1}^N K(x,X_i) f(X_i),
\qquad
(\mathcal K f)(x) = \int K(x,y)\, f(y)\, \dd\nu(y),
\]
where $x\in E$ and $f\in\mathcal H_K$.
Then, as $N\to\infty$,
\begin{equation}
    \|\widehat{\mathcal K}_N - \mathcal K\|_{2} \to 0 \quad \text{almost surely},
    \label{eq:HSconv}
\end{equation}
with $\|\cdot\|_{2}$ being the Hilbert--Schmidt norm on $\mathcal{H}_K$.
Consequently,
\begin{equation}
    \|\widehat{\mathcal K}_N - \mathcal K\|_{B(\mathcal{H}_K)} \to 0
\quad \text{almost surely.}
\label{eq:normconv}
\end{equation}
\end{thm}
Theorem~\ref{thm:as-normcongergence} is a variant of known results: the convergence of the spectra was established in~\cite{KoGi00}, and a concentration inequality for $\|\widehat{\mathcal K}_N-\mathcal K\|_2$, which gives the rate $O(N^{-1/2})$ in probability, can be found in~\cite{RoBeDeVi10}. We include the short proof for completeness. It makes use of the strong law of large numbers (SLLN) in separable Banach spaces, see~\cite[Corollary~7.10]{LedouxTalagrand2011}.

\begin{proof}
    The Hilbert space $\mathfrak{S}_2(\mathcal{H}_K)$ of Hilbert--Schmidt operators on $\mathcal{H}_K$ is separable, since so is $\mathcal{H}_K$. Set
\begin{equation}
    \xi_i \coloneq |k_{X_i}\rangle\langle k_{X_i}|. 
\end{equation}
The random operators $\xi_1,\xi_2,\dots \in \mathfrak{S}_2(\mathcal{H}_K)$ are independent and identically distributed, and
\begin{equation}
    \|\xi_i\|_{2} = \|k_{X_i}\|^2_{\mathcal{H}_K} = K(X_i,X_i)\leq \kappa.
\end{equation}
The SLLN in Hilbert space thus gives
\begin{equation}
    \Bigl\|\frac{1}{N} \sum_{i=1}^N \xi_i - \mathbb{E} \xi_1 \Bigr\|_{2} \to 0
\quad \text{almost surely,}
\end{equation}
as $N\to\infty$.
In view of~\eqref{eq:empDirac} and~\eqref{eq:KDirac}, this proves~\eqref{eq:HSconv}. Finally,
\begin{equation}
    \|A\|_{B(\mathcal{H}_K)} \leq \|A\|_{2},
\end{equation}
for every Hilbert--Schmidt operator $A\in \mathfrak{S}_2(\mathcal{H}_K)$, which proves~\eqref{eq:normconv}.
\end{proof}

\begin{rem}
The scalar SLLN applied to $K(X_i,X_i)$ also gives
\begin{equation}
    \operatorname{Tr}(\widehat{\mathcal K}_N) = \frac{1}{N}\sum_{i=1}^N K(X_i,X_i)\to \int K(x,x)\, \dd\nu(x)=\operatorname{Tr}(\mathcal K)
\quad \text{almost surely}.
\end{equation}

As a direct spectral consequence, by ordering the repeated eigenvalues of a nonnegative compact operator non-increasingly, and appending zeros when necessary,  
the Hoffman--Wielandt inequality~\cite{Bh97} gives $$
\sum_{j\ge0}|\lambda_j(\widetilde{K}_N)-\lambda_j(\mathcal K)|^2\le\|\widehat{\mathcal K}_N-\mathcal K\|_2^2\to0,
$$
which proves part~1 of Corollary~\ref{cor:convergence}.
\end{rem}

\begin{rem}[Trace-norm convergence]\label{rem:trace}
By~\eqref{eq:trnorm}, the random operators $\xi_i$ are bounded also in trace norm, and the space $\mathfrak{S}_1(\mathcal{H}_K)$ of trace-class operators on the separable Hilbert space $\mathcal{H}_K$ is a separable Banach space. Since the SLLN holds in separable Banach spaces~\cite[Corollary~7.10]{LedouxTalagrand2011}, the proof above yields $\|\widehat{\mathcal K}_N-\mathcal K\|_1\to0$ almost surely, and by Lidskii's inequality~\cite{Bh97} $\sum_{j\ge0}|\lambda_j(\widetilde{K}_N)-\lambda_j(\mathcal K)|\to0$ almost surely.
\end{rem}

\subsection{Spectral properties of the integral operator}\label{sec:integralop}
We now discuss the spectral problem of the integral operator $\SS$ introduced in~\eqref{eq:S-def}, for $M>0$. (The case $M=0$ is trivial: $\SS$ is then the orthogonal projection onto the constant functions, so that its only nonzero eigenvalue is $\lambda=1$, with eigenfunction $\Psi=1$, and its kernel consists of the functions of zero mean.) 
Since the integral kernel of $\SS$ is continuous and bounded, $\SS$ is a Hilbert--Schmidt operator on the Hilbert space $L^2(\R^3,\dd\rho)$, and  is self-adjoint. 
By compactness and self-adjointness~\cite{deOli09},
the nonzero spectrum consists of real eigenvalues of finite
multiplicity, with zero as the only possible accumulation point.
In particular, if the set of eigenvalues is infinite, they form a countable sequence converging to zero. 

In Sec.~\ref{sec:angular} we first prove the angular decomposition of $\SS$ for an arbitrary absolutely continuous spherically symmetric distribution, and then Theorem~\ref{thm:spherical}. In Sec.~\ref{sec:gauss} we obtain the explicit eigenvalues for the Gaussian distribution, proving Theorem~\ref{thm:main}. For a comparison, the spectral properties for the uniform distribution inside a sphere have been discussed in~\cite{SvCh08, FrMa08, SCS10, svidzinsky_sinc_exp, comparison_sinc_exp,ScSv09b}.

\subsubsection{Spherically symmetric distributions}\label{sec:angular}
Let $\rho$ be an absolutely continuous spherically symmetric probability measure on $\R^3$, so that 
\begin{equation}
\dd\rho(x)=\dd\rho_{\textup{r}}(r)\,\frac{\dd\hat{x}}{4\pi}
\end{equation}
as in Eq.~\eqref{eq:radialdecomp}, with $\rho_{\textup{r}}$ a probability measure on $\R_+$ and $\dd\xh$ the surface measure on $\mathbb{S}^2$. This implies that $\SS$ is symmetric with respect to rotations, that is
\begin{align*}
(\SS U_R\Psi)(x) =(U_R\SS\Psi)(x)
\end{align*}
where $U_R\colon \Psi(x)\mapsto (U_R\Psi)(x)=\Psi(R^{-1}x)$ is the unitary operator representing a rotation $R\in \mathrm{SO}(3)$ in $L^2(\R^3,\dd\rho)$, and we can diagonalise $\SS$ with respect to the  angular decomposition~\cite{ReSi75}
\begin{align}
L^2(\R^3,\dd\rho)=L^2(\R_+, \dd\rho_{\textup{r}})\otimes L^2\Bigl(\mathbb{S}^2,\frac{\dd\xh}{4\pi}\Bigr)=\bigoplus_{\ell=0}^{\infty}\bigoplus_{m=-\ell}^{\ell} \mathcal{H}_\textup{r}\otimes \SSpan(Y_{\ell}^m), 
\end{align}
where $\mathcal{H}_\textup{r}\coloneq L^2(\R_+,\dd\rho_{\textup{r}})$ is the radial Hilbert space. Indeed, we have that
\begin{align}\label{eq:Sdecomp}
\SS
=\bigoplus_{\ell=0}^{\infty}\bigoplus_{m=-\ell}^{\ell} \SS_{\ell,m}\otimes I_{\ell,m}
=\sum_{\ell=0}^{\infty}\sum_{m=-\ell}^{\ell} \SS_{\ell,m}\otimes \mathcal{P}_{\ell,m}
\end{align}
where $ \SS_{\ell,m}$ acts on $\mathcal{H}_\textup{r}$, $I_{\ell,m}$ is the identity operator on $\SSpan(Y_{\ell}^m)$, and $\mathcal{P}_{\ell,m}$ is the projection operator on $L^2(\mathbb{S}^2)$ acting as 
\begin{align*}
(\mathcal{P}_{\ell,m}\chi)(\xh)=Y_{\ell}^m(\xh)\int_{\mathbb{S}^2} Y_{\ell}^m(\xh') \chi(\xh')\,\dd\xh',\qquad \chi\in L^2(\mathbb{S}^2).
\end{align*}
Notice that although here we are employing \emph{real} spherical harmonics, the following results do not depend on the basis choice of $L^2(\mathbb{S}^2)$.

\begin{prop}\label{prop:S_lm}
The action of $ \SS_{\ell,m} $ on a radial function $\psi(r)\in\mathcal{H}_{\textup{r}}$ is given by
\begin{align}
(\SS_{\ell,m} \psi)(r)= j_\ell(\sqrt{M}r)\int_{0}^{\infty}   j_\ell(\sqrt{M}r') \psi(r') \,\dd\rho_{\textup{r}}(r').
\end{align}
\end{prop}
\begin{proof}
For any $\psi(r)\in\mathcal{H}_{\textup{r}}$ we have that
\begin{align*}
(\SS_{\ell, m} \psi)(r)=  (\langle Y_{\ell}^m| \SS Y_{\ell}^m \rangle\psi)(r)=\int_{\R_+}A(r,r')\psi(r')\, \dd\rho_{\textup{r}}(r')   
\end{align*}
where, the harmonics $Y_\ell^m$ being orthonormal with respect to $\dd\xh$,
\begin{equation*}
A(r,r')=\frac{1}{4\pi}\int_{(\mathbb{S}^2)^2} \sinc(\sqrt{M}|x-x'|)  Y_{\ell}^m(\xh) Y_{\ell}^m(\xh')\,\dd{\xh}\,\dd{\xh'}.
\end{equation*}
By recognising that $\sinc(|x|)$ is the Fourier transform of the uniform probability measure on $\mathbb{S}^2$, \begin{equation*}
\sinc(|x|)=\frac{1}{4\pi}\int_{\mathbb{S}^2}\e^{\iu x\cdot \hat{u}}\, \dd\hat{u},
\end{equation*}
we write
\begin{align*}
A(r,r')&=\frac{1}{(4\pi)^2} \int_{\mathbb{S}^2}\! \dd{\hat{u}}
\int_{\mathbb{S}^2} \! \dd{\xh}\,
\e^{\iu\sqrt{M} x\cdot\hat{u}} 
 Y_{\ell}^m(\xh)
\int_{\mathbb{S}^2} \! \dd{\xh'}\,
 \e^{-\iu\sqrt{M}x'\cdot\hat{u}} 
Y_{\ell}^m(\xh')\,\\
&=\frac{1}{(4\pi)^2} \int_{\mathbb{S}^2}  B(r,\hat{u}) \cc{B(r',\hat{u})} \,\dd{\hat{u}}
\end{align*}
where 
\begin{equation*}
B(r,\hat{u})=\int_{\mathbb{S}^2} \e^{\iu\sqrt{M}x\cdot\hat{u}} Y_{\ell}^m(\xh)\,\dd{\xh}.
\end{equation*}
By exploiting the well-known plane-wave expansion~\cite[Eqs.~(10.60.7) and~(14.30.9)]{NIST}
\begin{equation*}
\e^{\iu k \cdot x}=4\pi \sum_{\ell=0}^\infty \sum_{m=-\ell}^{\ell} \iu^\ell j_\ell(|k||x|)\cc{Y_{\ell,m}(\hat{k})} Y_{\ell,m}(\hat{x})=4\pi \sum_{\ell=0}^\infty \sum_{m=-\ell}^{\ell} \iu^\ell j_\ell(|k||x|) Y_{\ell}^m(\hat{k}) Y_{\ell}^m(\hat{x}),
\end{equation*}
where the roles of $k$ and $x$ can be interchanged, we compute
\begin{align*}
B(r,\hat{u}) &=4\pi\int_{\mathbb{S}^2}\! \dd{\xh}\,
\sum_{\ell'=0}^\infty \sum_{m'=-\ell'}^{\ell'} \iu^{\ell'} j_{\ell'}(\sqrt{M}r) Y_{\ell}^m(\xh)\, Y_{\ell'}^{m'}(\hat{u}) Y_{\ell'}^{m'}(\xh)  \\
 &=4\pi \sum_{\ell'=0}^\infty \sum_{m'=-\ell'}^{\ell'} \iu^{\ell'} j_{\ell'}(\sqrt{M}r)  Y_{\ell'}^{m'}(\hat{u})\int_{\mathbb{S}^2}\! \dd{\xh}\,
Y_{\ell}^m(\xh)Y_{\ell'}^{m'}(\xh) \\  
  &=4\pi\,  \iu^{\ell} j_{\ell}(\sqrt{M}r) Y_{\ell}^m(\hat{u}).
\end{align*}
Substituting this result in the expression of $A(r,r')$ we get
\begin{align*}
A(r,r')&=  j_{\ell}(\sqrt{M}r) j_{\ell}(\sqrt{M}r') \int_{\mathbb{S}^2}
 Y_{\ell}^m(\hat{u})
Y_{\ell}^m(\hat{u})\,\dd \hat{u}\\
&= j_{\ell}(\sqrt{M}r) j_{\ell}(\sqrt{M}r'),
\end{align*}
which concludes the proof.
\end{proof}

As it turns out, $\SS_{\ell,m}$ does not depend on the `magnetic' quantum number $m$, signalling the presence of angular degeneracy: the eigenvalues of $\SS$ can be labelled by a single integer $\ell\in\{0,1,\dots\}$, and 
each $\lambda_\ell$ has multiplicity at least $2\ell+1$,
with equality whenever $\lambda_{\ell'}\ne\lambda_\ell$
for every $\ell'\ne\ell$. The system presents thus a multiplet structure reminiscent of the orbitals of a central-field atom. 
Moreover, since $\SS_{\ell,m}$ is a positive rank-one operator
with range spanned by $j_\ell(\sqrt M\,\cdot\,)$,
the radial eigenvalue equation
\begin{equation*}
(\SS_{\ell,m} -\lambda_\ell)\psi(r)=0
\end{equation*}
admits, up to a multiplicative constant, the unique non-vanishing solution
$j_\ell(\sqrt M r)$, from which we get the eigenvalue~\eqref{eq:lambdagen}, 
\begin{equation}
  \lambda_\ell=\int_0^\infty j_\ell^2(\sqrt M r)\,\mathrm d\rho_{\mathrm r}(r)
  =\big\|j_\ell(\sqrt M\,\cdot\,)\big\|^2_{\mathcal H_{\mathrm r}},
  \label{eq:lambdagenproof}
\end{equation}
already obtained in~\cite{BPC11}.
Since $\rho$ is absolutely continuous, its radial law
$\rho_{\mathrm r}$ is also absolutely continuous.
The zero set of $r\mapsto j_\ell(\sqrt M r)$ is discrete
and therefore has zero $\rho_{\mathrm r}$-measure.
Hence $\lambda_\ell>0$ for every $\ell\in\N$.

We can now prove the first of our two spectral results.

\begin{proof}[Proof of Theorem~\ref{thm:spherical}]
That $\SS$ is Hilbert--Schmidt and self-adjoint was observed at the beginning of Sec.~\ref{sec:integralop}. By Eq.~\eqref{eq:Sdecomp} and Proposition~\ref{prop:S_lm}, for each pair $(\ell,m)$ the operator $\SS_{\ell,m}\otimes\mathcal{P}_{\ell,m}$ has the single nonzero eigenvalue $\lambda_\ell$ given by~\eqref{eq:lambdagenproof}, with one-dimensional eigenspace spanned by $\psi_\ell\otimes Y_\ell^m$. Normalising in $L^2(\R^3,\dd\rho)$, and using $\int_{\mathbb{S}^2}|Y_\ell^m|^2\dd\xh/(4\pi)=1/(4\pi)$, gives the eigenfunctions
\begin{align*} 
\Psi_{\ell,m}(x)=
\psi_\ell(r)\,Y_{\ell}^m(\xh)=\sqrt{\frac{4\pi}{\lambda_\ell }}\, j_\ell(\sqrt{M} r)\, Y_{\ell}^m(\xh),
\end{align*}
which are real and, since each $\SS_{\ell,m}$ has rank one, exhaust the eigenfunctions with nonzero eigenvalue; this proves Eqs.~\eqref{eq:specdec}--\eqref{eq:eigenfunctions}. The eigenvalue $\lambda_\ell$ is thus shared by the $2\ell+1$ eigenfunctions $\Psi_{\ell,m}$, $|m|\le\ell$, and by no others unless $\lambda_{\ell'}=\lambda_\ell$ for some $\ell'\neq\ell$.

Since the kernel $K(x,y)=\sinc(\sqrt M|x-y|)$ is continuous and nonnegative definite, with $K(x,x)=\sinc(0)=1$, the operator $\SS$ is trace class with
\begin{equation*}
\Tr\SS=\int_{\R^3}\sinc(0)\,\dd\rho(x)=1,
\end{equation*}
which together with the spectral decomposition gives Eq.~\eqref{eq:tr1}; in particular the series $\sum_\ell(2\ell+1)\lambda_\ell$ converges and $\lambda_\ell\to0$.

Finally, by~\eqref{eq:Sdecomp},
\[
\ker(\SS)=\bigoplus_{\ell=0}^\infty\bigoplus_{m=-\ell}^{\ell}\Bigl(\{j_\ell(\sqrt{M}\,\cdot\,)\}^{\perp}\otimes\SSpan(Y_\ell^m)\Bigr),
\]
where $\{j_\ell(\sqrt{M}\,\cdot\,)\}^{\perp}$ is the orthogonal complement of a single vector in $\mathcal{H}_{\mathrm r}$, which is infinite dimensional because $\rho_{\textup{r}}$ has infinite support. Each summand is therefore infinite dimensional, and so is $\ker(\SS)$.
\end{proof}

\begin{proof}[Proof of Corollary~\ref{cor:eigenfun}] By using Eq.~\eqref{eq:Pellconv} and the fact that the empirical eigenfunctions are orthonormal we compute
\begin{align*}
|({U^{(\ell)}}^\dagger U^{(\ell)})_{nn'}-\updelta_{nn'}|&=\Bigl|\lambda_\ell \sum_{m=-\ell}^{\ell}\langle f_n|\Psi_{\ell,m}\rangle_{\HS}\langle \Psi_{\ell,m}|f_{n'}\rangle{}_{\HS}-\updelta_{nn'} \Bigr|\\
&= |\langle f_{n} | P^{(\ell)}  f_{n'}\rangle_{\HS}-\updelta_{nn'}| \\
&=| \langle f_{n} | (P^{(\ell)}-1)  f_{n'}\rangle_{\HS}|\\
&=| \langle f_{n} | (P^{(\ell)}-P_N^{(\ell)})  f_{n'}\rangle_{\HS}|\\
 &\le  \|P^{(\ell)}-P_N^{(\ell)}\|\to 0,
\end{align*}
and similarly we prove that $ U^{(\ell)} {U^{(\ell)}}^\dagger\to I$. By applying $P_N^{(\ell)}-P^{(\ell)}$ on $f_n$ with $n$ in the $\ell$-th multiplet and using again Eq.~\eqref{eq:Pellconv} we get
\begin{align*}
    \| P_N^{(\ell)}f_n-P^{(\ell)} f_n\|_{\HS}&=\Bigl\| f_n-\lambda_\ell \sum_{m=-\ell}^{\ell} \langle \Psi_{\ell,m}| f_n\rangle \Psi_{\ell,m}\Bigr\|_{\HS}\\
    &=\Bigl\| f_n-\sqrt{\lambda_\ell} \sum_{m=-\ell}^{\ell} U_{mn}^{(\ell)} \Psi_{\ell,m}\Bigr\|_{\HS}\to 0.
\end{align*}
The uniform convergence in Eq.~\eqref{eq:pwc1} then follows by observing that $\HS$ consists of continuous bounded functions $f$ with
\begin{equation*}
    \norm{f}_{L^\infty}=\sup_{x\in\R^3}|f(x)| \leq \norm{f}_{\HS},
\end{equation*}
see Eqs.~\eqref{eq:repprop}--\eqref{eq:repprop2}.  To prove Eq.~\eqref{eq:pwc3}, let us first observe that   
\begin{align*}
     \Bigl| \sqrt{N} v_{n,i} - \sum_{m=-\ell}^\ell U_{mn}^{(\ell)}
    \Psi_{\ell,m}(X_i)\Bigr|&=\Bigl| \frac{1}{\sqrt{\widetilde{\lambda}_n}}f_{n}(X_i) - \sum_{m=-\ell}^\ell U_{mn}^{(\ell)}
    \Psi_{\ell,m}(X_i)\Bigr|\\
    &=\frac{1}{\sqrt{\widetilde{\lambda}_n}} \Bigl| f_{n}(X_i) -  \sqrt{\widetilde{\lambda}_n}\sum_{m=-\ell}^\ell U_{mn}^{(\ell)}
    \Psi_{\ell,m}(X_i)\Bigr|\\
    &\le \frac{1}{\sqrt{\widetilde{\lambda}_n}} \Bigl| f_{n}(X_i) -  \sqrt{\lambda_\ell}\sum_{m=-\ell}^\ell U_{mn}^{(\ell)}
    \Psi_{\ell,m}(X_i)\Bigr|\\
    & + \frac{1}{\sqrt{\widetilde{\lambda}_n}} \Bigl| (\sqrt{\lambda_\ell}-\sqrt{\widetilde{\lambda}_n})  \sum_{m=-\ell}^\ell U_{mn}^{(\ell)}
    \Psi_{\ell,m}(X_i)\Bigr|.
\end{align*}
The first term vanishes according to Eq.~\eqref{eq:pwc1}, while the second term vanishes by applying part~1 of  Corollary~\ref{cor:convergence}  and using the boundedness of $\Psi_{\ell,m}$ and the fact that $U^{(\ell)}$ is asymptotically unitary. Both bounds are uniform in $i$, which proves~\eqref{eq:pwc3}.
\end{proof}

\subsubsection{Gaussian distribution}\label{sec:gauss}
We now focus on the Gaussian measure with density~\eqref{eq:Gauss}, whose radial measure is given by Eq.~\eqref{eq:Gaussradial}.  We  prove the spectral properties of $\SS$ for the Gaussian cloud.
\begin{proof}[Proof of Theorem~\ref{thm:main}]
With the radial measure~\eqref{eq:Gaussradial}, the integral~\eqref{eq:lambdagen} reduces to Weber's second exponential integral~\cite[Sec.~13.31]{Wat44}, \cite[Eq.~(10.22.67)]{NIST} (see also~\cite[Eq.~(4.10)]{Tom13}), hence the eigenvalues admit the closed form
\begin{align*}
\lambda_\ell= \e^{-M} (-\iu)^\ell j_\ell(\iu M).
\end{align*}
The value~\eqref{eq:tr2} of $\Tr(\SS^2)$ can be computed
directly from the explicit eigenvalues using the
identity~\cite[Eq.~(10.60.13)]{NIST}
 \begin{gather*} 
 \sum_{n=0}^{\infty}(2n+1)(-1)^n j_n^2(r) =\frac{\sin(2r)}{2r}.
 \end{gather*}
 
Finally, by~\eqref{eq:lambda-formula} and~\eqref{eq:modBessel}, 
\[
  \lambda_\ell=\mathrm e^{-M}\sqrt{\frac{\pi}{2M}}\,I_{\ell+\frac12}(M).
\]
For $x>0$ and $\nu\geq\frac12$ one has $I_\nu(x)>I_{\nu+1}(x)>0$~\cite{Son65}. 
Taking $\nu=\ell+\frac12$ gives $\lambda_\ell>\lambda_{\ell+1}>0$ for all
$\ell\in\mathbb N$. Since the eigenvalues $\lambda_\ell$ are pairwise
distinct, by Theorem~\ref{thm:spherical} each $\lambda_\ell$ has multiplicity
exactly $2\ell+1$.

\end{proof}
The next Lemma can help for explicit calculations in $L^2(\R_+,\dd\rho_{\textup{r}})$, with  $\rho_{\textup{r}}$ the Maxwell-Boltzmann distribution~\eqref{eq:Gaussradial}.

Let
$\Her_n(r)$ be  the $n$-th (physicists') Hermite polynomial~\cite[Sec.~18.3]{NIST}.
\begin{lem}\label{lem:radial} Let
\begin{equation}\label{eq:radialbasis}
\phi_n(r)=\frac{(-1)^n}{\sqrt{2^{2n+1}(2n+1)!}}\,\frac{1}{r}\Her_{2n+1}\biggl(\frac{r}{\sqrt{2}}\biggr).
\end{equation}
 Then $\{\phi_n\}_{n\ge 0}$ is an orthonormal basis of  $L^2(\R_+,\dd\rho_{\textup{r}})$.
\end{lem} 
\begin{proof}
We start by recalling that the generalised Laguerre polynomials $\{\Lag_n^{(\alpha)}\}_{n\ge 0}$ form a complete basis of $L^2(\R_+,t^\alpha \e^{-t}\,\dd{t})$ and satisfy the orthogonality relation~\cite[Sec.~18]{NIST}
\begin{equation}\label{eq:laguerre}
\int_0^{\infty}\Lag_n^{(\alpha)}(t)\Lag_m^{(\alpha)}(t) t^\alpha \e^{-t}\,\dd t =\frac{\varGamma(n+\alpha+1)}{n!} \updelta_{nm}.
\end{equation}
We can adapt this basis for the Gaussian measure by a change of variable: setting $t=r^2/2$ we have
\begin{align*}
\int_0^{\infty}\Lag_n^{(\alpha)}(t)\Lag_m^{(\alpha)}(t) t^\alpha \e^{-t}\,\dd t=  \int_0^{\infty}\Lag_n^{(\alpha)}\biggl(\frac{r^2}{2}\biggr)\Lag_m^{(\alpha)}\biggl(\frac{r^2}{2}\biggr) \frac{r^{2\alpha+1}}{2^\alpha} \e^{-\frac{r^2}{2}} \,\dd{r},
\end{align*}
so that, up to a proportionality constant, $\dd\rho_\textup{r}$ is recovered for $\alpha=1/2$. Moreover, since
\begin{equation*}
\Lag_n^{(1/2)}\biggl(\frac{r^2}{2}\biggr)=\frac{(-1)^n}{2^{2n+\frac{1}{2}} n! }\frac{1}{r}\Her_{2n+1}\biggl(\frac{r}{\sqrt{2}}\biggr)
\end{equation*}
and
\begin{equation*}
\varGamma(n+\tfrac{3}{2})=\sqrt{\pi}\frac{(2n+2)!}{2^{2n+2}(n+1)!},
\end{equation*}
we get the adapted orthonormality relation
\begin{align*}
\int_0^{\infty}\phi_n(r)\phi_m(r) \,\dd\rho_\textup{r}(r)=\updelta_{nm}.
\end{align*}
\end{proof}
\begin{rem}[Explicit zero modes]
Zero modes can be constructed explicitly with the help of Lemma~\ref{lem:radial}. For any $\alpha\in\R$ and $n\in \N$ let
\begin{equation}
\phi_{n,\alpha}(r)=\frac{1}{\sqrt{1+\alpha^2}}\phi_n(r)+\frac{\alpha}{\sqrt{1+\alpha^2}}\phi_{n+1}(r),
\end{equation}
where $\phi_n(r)$ are the basis functions~\eqref{eq:radialbasis} of the radial Hilbert space. By using~\cite[Eq.~(7.388.1)]{GrRy14}, we find the closed expression
\begin{align*}
(\SS_{0,0}\phi_{n,\alpha})(r)=\frac{1}{\sqrt{1+\alpha^2}} \e^{-\frac{M}{2}}j_0(\sqrt{M}r) \bigl(B_n+\alpha B_{n+1}\bigr)
\end{align*}
with $B_n=M^n/\sqrt{(2n+1)!}$. Thus, by choosing
\begin{align*}
\alpha_n=-\frac{B_n}{B_{n+1}}=-\frac{\sqrt{2(2n+3)(n+1)}}{M}
\end{align*}
we have that $ \phi_{n,\alpha_n}\otimes Y_{0}^0\in\ker(\SS)$ for any $n\in \N$. These zero modes are linearly independent, since $\phi_{n,\alpha_n}$ is a combination of $\phi_n$ and $\phi_{n+1}$ with nonzero coefficients.
\end{rem}

% % % % % % % % % % % % % % % % % % % % % % % % % % % % % % % % % % % % % %

Finally, we prove the result employed in Sec.~\ref{sec:triplet}.

\begin{proof}[Proof of Proposition~\ref{prop:UR}]
Fix $n\in\{1,2,3\}$ and, for all $i=1,\ldots,N$, set $$
e_{n,i}\coloneq\sqrt{N}v_{n,i}-\sum_{m'=-1}^{1}U^{(1)}_{m'n}\Psi_{1,m'}(X_i),
$$ so that $\max_{1\le i\le N}|e_{n,i}|\to0$ almost surely by Eq.~\eqref{eq:pwc3}. Then
\begin{equation*}
\frac{d_n}{\sqrt{N}}=\frac{1}{N}\sum_{i=1}^N X_i\,\sqrt{N}v_{n,i}
=\sum_{m'=-1}^1 U^{(1)}_{m'n}\,\frac{1}{N}\sum_{i=1}^N X_i\,\Psi_{1,m'}(X_i)+\frac1N\sum_{i=1}^N X_i\,e_{n,i}.
\end{equation*}
The norm of the last term is bounded by $\max_{i}|e_{n,i}|\,\frac1N\sum_{i}|X_i|$, which vanishes almost surely by the SLLN. Since $\Psi_{1,m'}$ is bounded and $\mathbb{E}|X_1|<\infty$, the SLLN also gives
\begin{equation*}
\frac{1}{N}\sum_{i=1}^N X_{i,k}\,\Psi_{1,m'}(X_i)\to\int_{\R^3}x_k\,\Psi_{1,m'}(x)\,\dd\rho(x)=c\,\updelta_{\sigma(k),m'},\qquad k=1,2,3,
\end{equation*}
almost surely, where we used $x_k=\sqrt{4\pi/3}\,r\,Y_1^{\sigma(k)}(\xh)$, the orthonormality of the spherical harmonics with respect to $\dd\xh$, the factorisation~\eqref{eq:radialdecomp} of $\rho$, and the explicit computation of the radial integral,
\begin{equation*}
    c\coloneq\frac{1}{\sqrt{3\lambda_1}}
    \int_0^\infty r\,j_1(\sqrt M r)\,\dd\rho_{\mathrm r}(r)
    =\sqrt{\frac{M}{3\lambda_1}}\,\e^{-M/2}>0.
\end{equation*}
Since $|U^{(1)}_{m'n}|\le1$ by the Cauchy--Schwarz inequality, we get, almost surely,
\begin{equation*}
\frac{d_{n,k}}{\sqrt N}-c\,U^{(1)}_{\sigma(k)n}\to0,\qquad k=1,2,3.
\end{equation*}
As $U^{(1)}$ is asymptotically orthogonal, $|d_n|/\sqrt{N}\to c$, and therefore $R_{n,k}=d_{n,k}/|d_n|$ satisfies $R_{n,k}-U^{(1)}_{\sigma(k)n}\to0$. Setting $k=\sigma^{-1}(m)$ gives Eq.~\eqref{eq:UR}.
\end{proof}

\section*{Statements and Declarations}

\subsection*{Funding}
We acknowledge support from Istituto Nazionale di Fisica Nucleare INFN through the project ``QUANTUM'', 
from the Italian National Group of Mathematical Physics (GNFM-INdAM),
from Projects PN-RIC Q-SUD (Q-SUD B99H26000380007) and PN-RIC QUANTAS (SYNERGIA B99H26000410007), and
from the Italian funding within the ``Budget MUR - Dipartimenti di Eccellenza 2023--2027'' - Quantum Sensing and Modelling for One-Health (QuaSiModO).

\subsection*{Competing interests}
The authors have no relevant financial or non-financial interests to disclose.

\subsection*{Data availability}
All synthetic data presented in the paper were generated through numerical simulations and can be
reproduced using the methods described herein. The corresponding simulation codes are available
from the authors upon reasonable request.

\subsection*{AI use disclosure} 
AI assistance was used for general editing, literature search and  proofreading. 

\appendix

\section{Derivation of the properties of the spectrum in Sec.~\ref{sec:gaussian}}\label{app:derivation}

By exploiting the representation of the eigenvalues in Eq.~\eqref{eq:modBessel}, 
\begin{equation*}
\lambda_\ell=\e^{-M}\sqrt{\frac{\pi}{2M}} I_{\ell+\frac{1}{2}}(M),
\end{equation*}
the asymptotics~\eqref{eq:asym1}--\eqref{eq:asym3}  follow from the known asymptotics of the
modified Bessel functions, see \cite[Sec.~10]{NIST} (for~\eqref{eq:asym3} use $I_\nu(M)\sim(M/2)^\nu/\varGamma(\nu+1)$ as $\nu\to\infty$ and Stirling's formula).

To prove~\eqref{eq:large-cloud-profile}, we use the integral
representation
\begin{equation}
    \lambda_\ell
    =\frac12\int_{-1}^{1}\e^{-M(1-t)}P_\ell(t)\,\dd t,
\end{equation}
where $P_\ell$ is the Legendre polynomial of degree $\ell$.
With $u=M(1-t)$, this becomes
\begin{equation}
    2M\lambda_\ell
    =\int_0^{2M}\e^{-u}P_\ell(1-u/M)\,\dd u.
\end{equation}
For $\ell=\lfloor s\sqrt M\rfloor$ and fixed $s>0$,
the Mehler--Heine formula~\cite[Eq.~(18.11.5)]{NIST} gives
\begin{equation}
    P_{\lfloor s\sqrt M\rfloor}(1-u/M)
    \longrightarrow J_0(s\sqrt{2u})
\end{equation}
for each fixed $u\ge0$.
Since $|P_\ell(t)|\le1$ for $t\in[-1,1]$, dominated convergence
yields
\begin{equation}
    \lim_{M\to\infty}2M\lambda_{\lfloor s\sqrt M\rfloor}
    =\int_0^\infty\e^{-u}J_0(s\sqrt{2u})\,\dd u
    =\e^{-s^2/2},
\end{equation}
where the last equality follows
from~\cite[Eq.~(10.22.51)]{NIST}.
The case $s=0$ follows directly from
$2M\lambda_0=1-\e^{-2M}$.

Finally, we have
\begin{equation}
    \sum_{\ell=0}^{\lfloor a\sqrt M\rfloor}(2\ell+1)\lambda_\ell
    =\int_0^{(\lfloor a\sqrt M\rfloor+1)/\sqrt M}
       s\,\bigl(2M\lambda_{\lfloor s\sqrt M\rfloor}\bigr)\,\dd s.
\end{equation}
Since $0\le2M\lambda_\ell\le2M\lambda_0\le1$,
another application of dominated convergence gives
\begin{equation}
    \lim_{M\to\infty}
    \sum_{\ell=0}^{\lfloor a\sqrt M\rfloor}(2\ell+1)\lambda_\ell
    =\int_0^a s\e^{-s^2/2}\,\dd s
    =1-\e^{-a^2/2},
\end{equation}
which proves~\eqref{eq:large-cloud-weight}.

Since the eigenvalues accumulate at $0$ as $\ell\to\infty$, the asymptotics of the counting function $\#\{\lambda_\ell\ge \lambda\}$ for small $\lambda$ is related, in particular, to the large $\ell$ asymptotics of the eigenvalues, 
\begin{equation}\label{eq:asymproof}
	\lambda_\ell\sim \frac{\e^{-M}}{2\sqrt{2}\,\ell}\Bigl(\frac{M\e}{2\ell}\Bigr)^\ell.
\end{equation}
Recall that each $\lambda_k$ has multiplicity $2k+1$, hence the number of eigenvalues of $\SS$ (counted with multiplicity) that are larger than or equal to $\lambda_\ell$ is
\begin{equation*}
\sum_{k=0}^{\ell}(2k+1)=(\ell+1)^2\sim \ell^2,\qquad \ell\to\infty.
\end{equation*} 
On the other hand, by Eqs.~\eqref{eq:yl} and~\eqref{eq:asymproof} we have $y_\ell=\ell\log(\ell)+\log(2\sqrt{2}\,\ell)+o(1)\sim\ell\log(\ell)$, and inverting this relation for $\ell$ we get that
\begin{equation*}
\ell \sim \frac{y_\ell}{W_0(y_\ell)}
\end{equation*}
where $W_0(r)$ is the principal branch of the Lambert function~\cite{Corless96}. Hence for the rescaled counting function defined in Eq.~\eqref{eq:count} we get
\begin{equation}
\Ncount(y) \sim \biggl(\frac{y}{W_0(y)}\biggr)^2,\qquad \text{ as $y\to \infty$},
\end{equation}
and the asymptotics~\eqref{eq:countasym} is obtained by using the known asymptotics of $W_0(r)$ as $r\to\infty$~\cite[Eq. (4.19)]{Corless96}, 
\begin{equation*}
     W_0(r)=\log (r)-\log(\log (r))+\frac{\log(\log (r))}{\log (r)}+O\biggl(\Bigl(\frac{\log(\log (r))}{\log (r)}\Bigr)^2\biggr).
\end{equation*}

\section{Maximum radius of a Gaussian cloud}\label{app:radius}
Let $(X_i)_{i\ge1}$ be an i.i.d.\ sequence of standard
Gaussian random vectors in $\R^3$. For $N\ge1$, set
\begin{equation}\label{eq:Ri}
    R_i\coloneq |X_i|=\sqrt{X_{i,1}^2+X_{i,2}^2+X_{i,3}^2},\qquad
    R_{\max,N}\coloneq\max\{R_1,\dots,R_N\}.
\end{equation}
In this appendix we estimate $\mathbb{E}R_{\max,N}$ for large $N$, obtaining
\begin{prop} As $N\to\infty$, 
    \begin{equation}
    \label{eq:as-conv_max}
   \frac{R_{\max,N}}{\sqrt{2\log (N)}} \to 1,\quad \text{almost surely.}
\end{equation}
Moreover, 
\begin{equation}\label{eq:rmaxsimple}
    \mathbb{E}R_{\max,N}=\sqrt{2\log (N)}+\frac{1}{2}\frac{\log(\log (N))}{\sqrt{2\log (N)}}+\frac{\gamma_{\textup{EM}}+\tfrac{1}{2}\log(\tfrac{4}{\pi})}{\sqrt{2\log (N)}}
    +o\bigl((\log N)^{-1/2}\bigr),    
\end{equation}
where $\gamma_{\textup{EM}}=0.577\ldots$ is the Euler--Mascheroni constant.
\end{prop}
\begin{proof}
The random variables $(R_i)_{1\le i \le N}$ are i.i.d.\ with the chi distribution with three degrees of freedom (namely, the Maxwell--Boltzmann distribution), whose cumulative distribution function is
\begin{equation}\label{eq:cdfR}
    F(r)=\Erf\biggl(\frac{r}{\sqrt{2}}\biggr)-\sqrt{\frac{2}{\pi}}\,r\,\e^{-r^2/2},\qquad r\ge0,
\end{equation}
with $\Erf(r)=\frac{2}{\sqrt{\pi}}\int_{0}^{r}\e^{-t^2}\dd t$ the Gaussian error function.

The leading term  $\sqrt{2\log (N)}$ of~\eqref{eq:rmaxsimple} can be derived using the inequalities
\begin{equation}
\label{eq:ineq_tail_Fr}
\sqrt{\frac{2}{\pi}}\,r\,\e^{-r^2/2}  \leq   1-F(r) \leq 2\sqrt{\frac{2}{\pi}}\,r\,\e^{-r^2/2},\qquad r\geq1.
\end{equation}
Combining the union bound  $\Prob(R_{\max,N}>r)\le N\Prob(R_1>r)$, and the exact identity $\Prob(R_{\max,N}\le r)=F(r)^N$ with the inequalities~\eqref{eq:ineq_tail_Fr}  already give $R_{\max,N}/\sqrt{2\log (N)}\to1$ in probability. 

For every $\epsilon\in(0,1)$, the same tail bounds imply
\begin{equation}
\sum_{k=1}^{\infty}
\Prob\left(
\left|\frac{R_{\max,2^k}}{\sqrt{2\log(2^k)}}-1\right|
>\epsilon
\right)<\infty.
\end{equation}
The Borel-Cantelli lemma therefore gives almost sure
convergence along $N=2^k$. Monotonicity of $R_{\max,N}$, together with $\log(2^{k+1})/\log(2^k)\to1$, extends this convergence to all $N$, proving~\eqref{eq:as-conv_max}.

The subleading terms, and in particular the constant $\gamma_{\textup{EM}}$, require the finer information provided by extreme value theory, which we now recall.
 Suppose that there are constants $a_N>0$ and $b_N\in\R$ such that
\begin{equation}\label{eq:FTG}
\lim_{N\to\infty}\Prob\Bigl(\frac{R_{\max,N}-b_N}{a_N}\le r\Bigr)=G(r)\coloneq\exp(-\e^{-r}),\qquad r\in\R,
\end{equation}
i.e.\ that $F$ belongs to the maximum domain of attraction of the Gumbel distribution $G$. Since $R_1$ has moments of every order, the convergence in distribution~\eqref{eq:FTG} is accompanied by the convergence of the moments~\cite[Prop.~2.1]{Res87}; in particular, 
$$
\mathbb{E}(R_{\max,N})=b_N+a_N\gamma_{\textup{EM}}+o(a_N),
$$
since $\gamma_{\textup{EM}}=\int_\R r\,\dd G(r)$ is the mean of the Gumbel law. It thus remains to identify $a_N$ and $b_N$.

Let  $\widetilde F$ be the distribution function, defined for $r$ large enough, such that $1-\widetilde F(r)=\sqrt{2/\pi}\,r\,\e^{-r^2/2}$. The tails  of $F$ and $\widetilde{F}$ are equivalent, $\lim_{r\to\infty}(1-F(r))/(1-\widetilde F(r))=1$, so $F$ and $\widetilde F$ belong to the same maximum domain of attraction and share the same normalising constants~\cite[Prop.~1.19]{Res87}. Moreover $\widetilde F$ satisfies the von Mises condition~\cite[Prop.~1.1]{Res87},
\begin{equation}
    \lim_{r\to\infty} \frac{\widetilde{F}''(r)\bigl(1-\widetilde{F}(r)\bigr)}{\bigl(\widetilde{F}'(r)\bigr)^2}
    =\lim_{r\to\infty}\frac{r^2(3-r^2)}{(r^2-1)^2}=-1,
\end{equation}
which guarantees~\eqref{eq:FTG} with
\begin{equation}\label{eq:aNbN}
    b_N=\widetilde{F}^{-1}(1-N^{-1}),\qquad
    a_N=g(b_N),\qquad g(r)\coloneq\frac{1-\widetilde{F}(r)}{\widetilde{F}'(r)}=\frac{r}{r^2-1} .
\end{equation}

The equation $N\bigl(1-\widetilde F(b_N)\bigr)=1$ defining $b_N$ reads
\begin{equation}\label{eq:bN}
    \frac{b_N^2}{2}=\log (N)+\log (b_N) +\frac{1}{2}\log\Bigl(\frac{2}{\pi}\Bigr),
\end{equation}
whose solution is $b_N=\sqrt{2\log (N)}+O\bigl((\log (N))^{-\frac{1}{2}}\log(\log (N))\bigr)$ at first order. Substituting this estimate back into the right-hand side of~\eqref{eq:bN} gives the refined asymptotic
\begin{equation}\label{eq:bNrefined}
    b_N=\sqrt{2\log (N)+\log(\log (N)) +\log(\tfrac{4}{\pi}) }+O\bigl((\log (N))^{-\frac{3}{2}}\log(\log (N)) \bigr),
\end{equation}
while $a_N=g(b_N)=b_N^{-1}+O(b_N^{-3})=(2\log (N))^{-1/2}+O\bigl((\log (N))^{-\frac{3}{2}}\log(\log (N))\bigr)$. Collecting the two contributions in $\mathbb{E}(R_{\max,N})=b_N+a_N\gamma_{\textup{EM}}+o(a_N)$ yields
\begin{equation}\label{eq:rmax}
    \mathbb{E}R_{\max,N}=\sqrt{2\log (N)+\log(\log (N)) +\log(\tfrac{4}{\pi}) }+\frac{\gamma_{\textup{EM}}}{\sqrt{2\log (N)}}
+o\bigl((\log N)^{-1/2}\bigr),  
\end{equation} 
and expanding the square root yields the claimed formula~\eqref{eq:rmaxsimple}.
\end{proof}

\end{document}